\documentclass[12pt]{article}

\usepackage{geometry} 	
\usepackage{setspace}   	
\usepackage{amsmath,amssymb,amsfonts,amsthm}		
\usepackage{bm}                                 

\usepackage{enumitem}

\usepackage{graphicx}
\usepackage{subcaption}

\usepackage{fancyhdr}			

\usepackage{xcolor}				
\usepackage{soul} 				

\usepackage{hyperref}			
	\hypersetup{colorlinks=true, citecolor = black, linkcolor = black, urlcolor=black}

\usepackage{tocloft}			

\usepackage{natbib}
\usepackage[USenglish]{babel}
\usepackage[style=iso]{datetime2} 

\usepackage[capitalise]{cleveref}

\usepackage[textsize=tiny]{todonotes} 
\usepackage{marginnote}
\newcommand{\mytodo}[2][]{{
 \let\marginpar\marginnote
 \reversemarginpar
 \todo[#1]{#2}}}

\usepackage{booktabs} 
\usepackage{multicol}
\usepackage{multirow}

\usepackage{array}
\newcolumntype{N}{c@{}S}
\newcolumntype{H}{>{\setbox0=\hbox\bgroup}c<{\egroup}@{}}
\newcolumntype{L}[1]{>{\raggedright\let\newline\\\arraybackslash\hspace{0pt}}m{#1}}
\newcolumntype{C}[1]{>{\centering\let\newline\\\arraybackslash\hspace{0pt}}m{#1}}
\newcolumntype{R}[1]{>{\raggedleft\let\newline\\\arraybackslash\hspace{0pt}}m{#1}}

\usepackage[round-mode=places, table-number-alignment=center]{siunitx}
\usepackage{lscape} 

\usepackage[raggedright]{titlesec} 
\makeatletter
\renewcommand*{\@seccntformat}[1]{\csname the#1\endcsname\hspace{20pt}} 
\makeatother

\definecolor{darkpowderblue}{rgb}{0.0, 0.2, 0.6}
\definecolor{carmine}{rgb}{0.59, 0.0, 0.09}
\definecolor{cadmiumgreen}{rgb}{0.0, 0.42, 0.24}
\definecolor{burntorange}{rgb}{0.8, 0.33, 0.0}

\newcommand{\colW}[1]{{\color{white}{#1}}}

\newcommand{\bc}{\begin{center}}
	\newcommand{\ec}{\end{center}}
\newcommand{\be}{\begin{equation}}
	\newcommand{\ee}{\end{equation}}
\newcommand{\bea}{\begin{eqnarray}}
	\newcommand{\eea}{\end{eqnarray}}
\newcommand{\bean}{\begin{eqnarray*}}
	\newcommand{\eean}{\end{eqnarray*}}

\newtheorem{corollary}{Corollary}

\newtheorem{proposition}{Proposition}

\newtheorem{algo}{Algorithm}

\makeatletter
\newtheorem*{rep@theorem}{\rep@title}
\newcommand{\newreptheorem}[2]{%
\newenvironment{rep#1}[1]{%
 \def\rep@title{#2 \ref{##1}}%
 \begin{rep@theorem}}%
 {\end{rep@theorem}}}
\makeatother

\newreptheorem{theorem}{Theorem}
\newreptheorem{proposition}{Proposition}

\newcommand{\mean}{\mathbb{E}}

\newcommand{\reals}{\mathbb{R}}

\newcommand\blfootnote[1]{%
  \begingroup
  \renewcommand\thefootnote{}\footnote{#1}%
  \addtocounter{footnote}{-1}%
  \endgroup
}

\let\tempone\itemize
\let\temptwo\enditemize
\renewenvironment{itemize}{\tempone\addtolength{\itemsep}{2pt}}{\temptwo}

\newcommand*{\plotPath}{Figures}%

\usepackage{multicol}
\usepackage{comment}
\usepackage{longtable}
\usepackage{algorithm}         
\usepackage{algpseudocode}     

\begin{document}



\title{ \fontsize{19}{25}\selectfont \textbf{Sequential ABCs to Estimate Nonlinear DSGEs}}

\author{%
\begin{normalsize}
\begin{minipage}{0.3\textwidth}
	\centering
	\hspace*{1pt}Marko Mlikota\blfootnote{
		\setlength{\baselineskip}{4mm} \fontsize{9}{11}\selectfont Correspondence: Mlikota: Department of International Economics, Geneva Graduate Institute (IHEID), 1202 Geneva, Switzerland, marko.mlikota@graduateinstitute.ch.
		Scheidegger: Department of Economics, HEC Lausanne, University of Lausanne, 1015 Lausanne, Switzerland, and Grantham Research Institute, London School of Economics, simon.scheidegger@unil.ch.
		Schorfheide: Department of Economics, University of Pennsylvania, Philadelphia, PA 19104-6297, United States, schorf@ssc.upenn.edu.
		} \\ \emph{\small Geneva Graduate Institute \\ \colW{.}}
\end{minipage}
\begin{minipage}{0.3\textwidth}
	\centering
	Simon Scheidegger \\ \emph{\small University of Lausanne, \\ Grantham Institute, LSE}
\end{minipage}
\begin{minipage}{0.3\textwidth}
	\centering
	Frank Schorfheide \\ \emph{\small University of Pennsylvania, \\ CEPR, PIER, NBER}
\end{minipage}
\end{normalsize}
}

\date{\vspace*{10pt} {\normalsize This Version: \today} 
}
\maketitle


\vspace*{-20pt}

\begin{abstract}
	\noindent The estimation of nonlinear dynamic stochastic general equilibrium (DSGE) models poses two computational challenges: the model has to be solved for many parameter values, and the likelihood function has to be approximated with a nonlinear filter. Each challenge has been circumvented individually, and we combine the two ideas in a Bayesian procedure. We embed approximate Bayesian computation (ABC), which only requires simulating the model and comparing simulated to observed sample statistics, into a sequential Monte Carlo algorithm that lowers the kernel bandwidth adaptively and stops before the approximation of the ABC likelihood becomes unstable. The model is solved once with a neural network surrogate that covers the entire prior support. We illustrate the method with an irreversible investment model. (JEL C11, C15, C45, C63)
\end{abstract}


\thispagestyle{empty}

%
%
%
%
%
%

\clearpage
\setcounter{page}{1}

\section{Introduction}
\label{sec:intro}

Dynamic stochastic general equilibrium (DSGE) models with strong nonlinearities, such as occasionally-binding constraints,  have become an important tool of modern macroeconomics. The Bayesian estimation of such models is computationally costly for two reasons. First, the model has to be solved with a global nonlinear method, and in a conventional implementation the solution is recomputed for every parameter value that is visited by the posterior sampler. Second, the state-space representation of the solved model is nonlinear, and the likelihood function has to be approximated with a nonlinear filter. Each of these two challenges has been circumvented individually. 
Neural network surrogates deliver the model solution for all parameter values at once,
and estimators that match simulated sample statistics do not require a filter. In this paper we combine the two ideas in a Bayesian procedure: we embed approximate Bayesian computation (ABC) into an adaptive sequential Monte Carlo (SMC) algorithm and pair it with a neural network surrogate for the model solution. 

ABC methods were developed in population genetics for models from which it is easy to simulate, but for which the likelihood function cannot be evaluated (see \citealp{TavareEtAl1997} and \citealp{PritchardEtAl1999}). The basic idea is to draw parameters from the prior distribution, simulate data from the model, and retain the parameter draws for which a vector of sample statistics computed from the simulated data is close to its counterpart in the observed data. \cite{BeaumontZhangBalding2002}, who coined the term ABC, replace the accept-reject step by a smooth kernel with bandwidth $h$ that weights the draws according to the discrepancy between simulated and observed statistics. The posterior that is being approximated differs from the conventional posterior in two respects: it conditions on the sample statistics instead of the full sample, and it is smoothed by the kernel. Because the rejection sampler becomes very inefficient as the bandwidth shrinks, ABC has subsequently been embedded into Markov chain Monte Carlo (MCMC) algorithms (e.g. \citealp{MarjoramEtAl2003}) and into SMC algorithms (e.g. \citealp{SissonFanTanaka2007}, \citealp{BeaumontEtAl2009} 
and \citealp{DelMoralDoucetJasra2012}). The handbook edited by \cite{SissonFanBeaumont2019} provides a comprehensive treatment.

Our algorithm closely follows the adaptive SMC-ABC sampler of \cite{DelMoralDoucetJasra2012}. We present it in a form that is familiar from SMC samplers for DSGE models, e.g. \cite{herbst2014sequential,HerbstSchorfheide2015}, and make three modifications. First, the likelihood function used in the SMC sampler is replaced by an average of kernel evaluations across multiple samples that are simulated for each particle. Second, the sequence of bridge distributions is generated by decreasing bandwidths instead of increasing values of the tempering parameter.  Third, the bandwidths are chosen adaptively to control the decline of the effective sample size (ESS) from one stage to the next. Because the simulated samples are treated as part of the particle, the mutation step is a pseudo-marginal Metropolis-Hastings (MH) step in the sense of \cite{AndrieuRoberts2009}, and the algorithm is closely related to SMC samplers for nonlinear state-space models in which the likelihood function is approximated with a particle filter. In fact, the bandwidth $h$ can be interpreted as the standard deviation of a measurement error in the sample statistics, and lowering it is a form of tempering that is similar to the tempered particle filter of \cite{HerbstSchorfheide2019}.

The analogy also highlights the main limitation of ABC. Unlike a particle filter, ABC simulates entire trajectories without regard to the data. As the bandwidth is lowered, fewer and fewer of the simulated samples generate statistics that are close to the observed ones, and the Monte Carlo approximation of the ABC likelihood becomes unstable. Thus, the bandwidth cannot be driven to zero. \cite{DelMoralDoucetJasra2012} recognize this problem and stop lowering the bandwidth once the acceptance rate of the MH step falls below a threshold. We propose to monitor the source of the problem directly: we track the dispersion of the kernel evaluations across the $M$ simulations of a particle and stop reducing the bandwidth once it exceeds a threshold. This threshold can be interpreted in terms of the effective number of simulations per particle and the standard deviation of the log likelihood approximation, which connects it to the guidance on the precision of likelihood estimates in the particle MCMC literature. We illustrate the properties of the algorithm and the stopping rule with a simple AR(1) model, for which the ABC posterior can be compared to a benchmark.

The SMC-ABC algorithm simulates the model at every parameter value that is proposed in the mutation step, which in our application amounts to approximately 80,000 to 90,000 parameter values per run. Solving a nonlinear DSGE model that many times is prohibitively costly. We therefore solve the model only once, prior to the estimation, using a deep equilibrium net (DEQN) as in \cite{AzinovicGaegaufScheidegger2022}. By treating the parameters as additional state variables, the trained neural network encodes the decision rules for all parameter values in a bounded domain, which we take to be the support of the prior distribution. The cost of solving the model is thereby amortized: obtaining the decision rules for a new parameter value amounts to evaluating the network, and the same surrogate can be reused for other data sets, sample statistics, and configurations of the SMC-ABC algorithm.

We apply the method to a stochastic growth model with irreversible investment that is driven by a productivity and a preference shock. Based on a simulated sample of 80 observations of output and consumption, we estimate four parameters by targeting the means and the autocovariances of order zero and one of the two series. The discrepancies between simulated and observed statistics are weighted by the inverse of a covariance matrix that is obtained from an auxiliary vector autoregression (VAR). We find that the SMC-ABC approximations are stable across repeated runs of the algorithm: the standard deviation of the posterior mean approximations is less than one tenth of the posterior standard deviation for each parameter. The posterior distributions of the capital share, the steady-state level of output, and the autocorrelation of the preference shock are concentrated near the values of the data generating process (DGP), whereas the autocorrelation of the productivity shock is only weakly identified by the statistics that we target, and its posterior is sensitive to the terminal bandwidth. A run of the algorithm with 1,000 particles and 100 to 200 simulations per particle takes approximately half an hour on 12 cores.

Our paper is related to several strands of the literature. The likelihood-based estimation of nonlinear DSGE models with a particle filter was pioneered by \cite{Fernandez-Villaverde2007a}. Applications to models with occasionally-binding constraints include \cite{Gust2012} and \cite{AruobaEtAl2021}. Particle filters require a nondegenerate measurement density, which is typically obtained by augmenting the model with measurement errors, which for larger models tend to deliver noisy likelihood approximations (see \citealp{HerbstSchorfheide2019} for a discussion and a remedy). As an alternative, DSGE models have been estimated by matching sample statistics, either with the simulated method of moments and indirect inference (e.g. \citealp{RugeMurcia2012}, building on \citealp{DuffieSingleton1993}, \citealp{SmithAA1993} and \citealp{GourierouxMonfortRenault1993}) or with Bayesian limited-information methods that are based on the asymptotic distribution of sample statistics such as moments or impulse responses (see \citealp{Kim2002} and, for an application to a linearized DSGE model, \citealp{ChristianoEichenbaumTrabandt2016}). ABC uses the same type of information as these estimators, but it relies on the finite-sample distribution of the statistics, which is obtained by simulation. \cite{ForneronNg2018} study the relationship between ABC and simulated minimum distance estimators.

ABC-type estimators have been applied to DSGE models before. \cite{CreelKristensen2013} propose a Bayesian indirect likelihood estimator, which is the posterior mean of the parameters conditional on a vector of sample statistics. It is computed by a nonparametric regression of parameter draws from the prior on statistics simulated from the model, and is closely related to the ABC implementation of \cite{BeaumontZhangBalding2002}. In a Monte Carlo study the authors apply the estimator to a small-scale DSGE model that is solved with a third-order perturbation method and emphasize, as we do, that it requires neither a nonlinear filter nor measurement errors. Closest to our paper is \cite{Scalone2018}, who uses ABC to estimate a New Keynesian model with a zero lower bound constraint and documents in Monte Carlo experiments with an AR(1) model and a linearized real business cycle model that ABC posteriors are closer to the full-information posterior in small samples than posteriors obtained with a Bayesian limited-information approach. Our implementation differs in several dimensions. Scalone solves the model with the piecewise-linear approximation of \cite{GuerrieriIaociviello2015} and uses a rejection sampler: parameters are drawn from the prior, a single sample is simulated for each draw, and the draws with the smallest Euclidean distance between rescaled simulated and observed moments are retained. We use a global solution of the model that does not have to be recomputed during the estimation, and we embed ABC into an SMC sampler with a smooth kernel, a weight matrix, multiple simulations per particle, and an adaptive bandwidth sequence with an explicit stopping rule.

Neural networks are by now widely used to solve dynamic equilibrium models (see e.g. \citealp{MaliarMaliarWinant2021} and \citealp{AzinovicGaegaufScheidegger2022}). The idea of including parameters as pseudo states to obtain a surrogate for the solution over a range of parameter values goes back to \cite{Norets2012}, who approximates the solution of a dynamic discrete choice model by a neural network that is a function of states and parameters and is trained prior to the Bayesian estimation of the model. \cite{ScheideggerBilionis2019} use the idea for a different class of models: they compute global solutions of dynamic stochastic economies with continuous choices and approximate the value and policy functions by Gaussian processes. \cite{ChenDidisheimScheidegger2026} construct such a surrogate for a structural option pricing model, with the states and the parameters as inputs of a deep neural network, and use it to re-estimate the model repeatedly at low computational cost. Both Norets' network and this surrogate are fitted to model solutions that are pre-computed for a set of parameter values, whereas the DEQN that we use is trained directly on the equilibrium conditions and does not require any pre-computed solutions. 

In work that is closely related to ours, \cite{KaseMelosiRottner2027} combine such a neural network solution with a neural network approximation of the particle-filter likelihood to conduct full-information Bayesian inference for nonlinear representative- and heterogeneous-agent models, including models with a zero lower bound constraint, and \cite{DuarteFonseca2026} train neural networks that map parameters into moments and estimate the parameters by minimizing the distance between model-implied and observed moments. Our approach is Bayesian, like the former, and moment-based, like the latter. It does not require a filter, measurement errors in the state-space representation of the model, or a second surrogate for the likelihood or moment function. Surrogates and approximating models have also been used to accelerate posterior samplers, e.g. in the delayed-acceptance MCMC algorithm of \cite{ChristenFox2005} and the SMC algorithms of \cite{BonLeeDrovandi2021} and \cite{MlikotaSchorfheide2024}. 

The remainder of the paper is organized as follows. Section~\ref{sec:primer} provides a brief introduction to ABC. The SMC-ABC algorithm is presented in Section~\ref{sec:smcabc}, where we also discuss its relationship to particle filtering, illustrate its properties in the context of an AR(1) model, and introduce the stopping rule for the bandwidth sequence. Section~\ref{sec:DSGE} describes the irreversible investment model and the construction of the neural network surrogate for its solution. The numerical illustration is presented in Section~\ref{sec:numerics}, and Section~\ref{sec:conclusion} concludes. Derivations for the DSGE model and details on the DEQN and its validation are relegated to the Appendix.

%
%
%
%
%
%

\section{An ABC Primer}
\label{sec:primer}



The starting point for ABC is the ability to simulate data from a probabilistic model that characterizes the distribution of data $Y$ given parameters $\theta$ through $p(Y|\theta)$. We use $Y_o$ to denote the observed data. Unlike traditional Bayesian methods, ABC does not require that the likelihood function $p(Y_o|\theta)$ can be evaluated. Let $p(\theta)$ denote the prior distribution, $S(Y)$ an $n_s \times 1$ vector of sample statistics such as the sample mean and autocovariances, and $K_h(\cdot)$ a kernel with bandwidth $h$. The kernel is a function of the $n_s \times 1$ vector of discrepancies $S(Y)-S(Y_o)$ and takes the form $K_h(x) = h^{-n_s} K(x/h)$, where $K(\cdot)$ is a probability density function (pdf) on $\reals^{n_s}$ that is maximized at zero. A prototypical ABC algorithm takes the following form:

\begin{algo}[Likelihood-free Rejection Sampling] \label{algo:primer.lfrejection} \hspace*{1cm}\\[-3ex]
	\begin{itemize}
		\item {\bf Inputs:} (i) A model comprising $p(Y|\theta)$ and $p(\theta)$. (ii) A vector of sample statistics $S(Y_o)$. (iii) A sampling density $g(\theta)$ with $g(\theta)>0$ whenever $p(\theta)>0$. (iv) Kernel $K_h(\cdot)$ that is maximized at zero, bandwidth $h$, constant $C$, number of draws $N$.
		\item {\bf Sampling:} For $i=1,\ldots,N$:
		\begin{enumerate}
			\item Generate $\theta \sim g(\theta)$.
			\item Simulate the model to obtain $Y \sim p(Y|\theta)$. Compute the sample statistics $S(Y)$.
			\item Set $\theta^i=\theta$ (accept) with probability 
			\be
			\frac{K_h\big(S(Y)-S(Y_o)\big)p(\theta)}{C g(\theta)} \le 1, \quad
			\mbox{where} \quad C \ge K_h(0) \sup_\vartheta \; \frac{p(\vartheta)}{g(\vartheta)},
			\ee
			otherwise return to Step 1.
		\end{enumerate}
		\item {\bf Output:} Draws $\theta^1,\ldots,\theta^N$ from the ABC posterior $p_{ABC}(\theta |S(Y_o))$.
	\end{itemize}
\end{algo}

The acceptance probability is high if the statistic $S(Y)$ computed from data simulated with parameter $\theta$ is close to the observed sample statistic $S(Y_o)$. To understand what the algorithm approximates, let ${\cal A}$ be a subset of the parameter space $\Theta$. The {\em joint} probability of accepting a proposed draw $\theta$ and the draw being in the set ${\cal A}$ is 
\bea
    \lefteqn{ \mathbb{P}_{ABC}\{ \theta \mbox{ is accepted}, \,  \theta \in {\cal A} |S(Y_o) \} } \\
    & = & \int \mathbb{I}\{ \theta \in {\cal A} \} \frac{ \left[ \int K_h\big(S(Y)-S(Y_o)\big)p(Y|\theta) dY\right]  p(\theta)}{C g(\theta)} g(\theta) d\theta. \nonumber
\eea 
We deduce that the conditional probability of obtaining a draw $\theta^i \in {\cal A}$ is given by
\be
    \mathbb{P}_{ABC}\{ \theta^i \in {\cal A} |S(Y_o)\} = \frac{ \int \mathbb{I}\{ \theta \in {\cal A} \} \left[\int K_h\big(S(Y)-S(Y_o)\big)p(Y|\theta) dY \right] p(\theta) d \theta}{ \int \left[ \int K_h\big(S(Y)-S(Y_o)\big) p(Y|\theta) dY \right] p(\theta) d \theta} .
\ee
In general, the ABC posterior is different from the true posterior distribution for two reasons. First, the kernel $K_h(\cdot)$ smooths the likelihood function. Second, the statistic $S(Y)$ is generally not sufficient for $\theta$, such that conditioning on $S(Y_o)$ instead of $Y_o$ entails a loss of information. It is convenient for the subsequent analysis to define the ABC likelihood function as
\be
    p_{ABC}(S(Y_o)|\theta) = \int K_h\big(S(Y)-S(Y_o)\big) p(Y|\theta) dY.
    \label{eq:primer.lh}
\ee

\noindent {\bf Example: Location Model.} Suppose that 
\be
    y_t \overset{iid}{\sim} {\cal N}(\theta,1) \; \; \mbox{for} \; \; t=1,\ldots,T, \quad \theta \sim {\cal N}(\underline{\theta},\underline{P}^{-1}), \quad S(Y) = \bar{Y} = \frac{1}{T} \sum_{t=1}^T y_t.
\ee
If the kernel $K_h(\cdot)$ is given by the pdf of a ${\cal N}(0,h^2)$, the ABC likelihood function in (\ref{eq:primer.lh}) becomes 
\be
	p_{ABC}(\bar{Y}_o|\theta) = 
	\int K_h\big(S(Y)-S(Y_o)\big)p(Y|\theta) dY 
	\propto \exp \left\{ - \frac{(\bar{Y}_o -\theta)^2}{2(1/T + h^2)}\right\},
	\label{eq:primer.abclh}
\ee
where $\propto$ denotes proportionality. Compared to the true likelihood, the ABC likelihood is less concentrated due to the presence of the bandwidth term, i.e. the kernel adds noise to the inference. 
In this simple example, however, as the kernel bandwidth $h \longrightarrow 0$, the ABC likelihood converges to the likelihood of the sufficient statistic $\bar{Y}_o$, which is proportional to the true likelihood. 

Combining this likelihood function with the prior distribution yields the ABC posterior
\be
    \theta|\bar{Y}_o \overset{ABC}{\sim} {\cal N}(\bar{\theta}_{ABC}, \bar{P}^{-1}_{ABC}), \quad 
	\bar{\theta}_{ABC} = \frac{\underline{P}}{\bar{P}_{ABC}} \underline{\theta} + \left( 1- \frac{\underline{P}}{\bar{P}_{ABC}} \right) \bar{Y}_o, \quad
	\bar{P}_{ABC} = \underline{P} + \frac{T}{1+T h^2}.
\ee
Because the ABC likelihood is less precise than the true likelihood function, the ABC posterior is more diffuse and puts more weight on the prior mean $\underline{\theta}$ than the true posterior. For fixed $h$, Monte Carlo averages of the draws $\theta^1,\ldots,\theta^N$ approximate moments under the ABC posterior $p_{ABC}(\theta| \bar{Y}_o)$. $\blacksquare$

This example suggests that it is desirable to choose a small bandwidth $h$. However, the smaller $h$, the less efficient Algorithm~\ref{algo:primer.lfrejection} becomes, because the rejection probability increases: the unconditional acceptance probability is $\int p_{ABC}(S(Y_o)|\theta) p(\theta) d\theta / C$, and because $C$ is bounded from below by a multiple of $K_h(0) = h^{-n_s}K(0)$, the acceptance rate falls at rate $h^{n_s}$ as $h \longrightarrow 0$. Thus, we will embed the rejection sampler in an SMC sampler that sequentially decreases the bandwidth $h$. 



\section{An SMC-ABC Algorithm}
\label{sec:smcabc}

Our SMC-ABC algorithm closely follows \cite{DelMoralDoucetJasra2012}. We describe the algorithm in Section~\ref{subsec:smcabc.algo} and then provide a numerical illustration in Section~\ref{subsec:smcabc.AR1}. 

\subsection{SMC-ABC}
\label{subsec:smcabc.algo}

SMC algorithms create a sequence of bridge posterior distributions $p_n(\theta|Y_o)$, $n=0,\ldots,N_h$, that lead from the prior distribution $p_0(\theta|Y_o) = p(\theta)$ to the target posterior $p_{N_h}(\theta|Y_o)$. In a generic SMC sampler the target is the posterior $p(\theta|Y_o)$. In the SMC-ABC algorithm below, the target is the ABC posterior $p_{ABC}(\theta|S(Y_o))$ associated with the terminal bandwidth $h_{N_h}$. At each stage $n$ the bridge posterior is approximated by a collection of particle values and weights $\{\theta^i_n, W_n^i\}_{i=1}^N$ that can be used to create Monte Carlo approximations of expectations of integrable functions $f(\theta)$,
\[
    \frac{1}{N} \sum_{i=1}^N W_n^i f(\theta_n^i) \approx \int f(\theta) p_n(\theta|Y_o) d\theta,
\]  
which become more accurate in the sense of a law of large numbers or a central limit theorem as the number of particles $N \longrightarrow \infty$. The computations in the SMC algorithm for each stage involve an updating of the particle weights and a mutation of the particle values. 

The subsequent SMC-ABC simulator replaces the likelihood function in a generic SMC sampler (see e.g. \citealp{HerbstSchorfheide2015}) with an ABC approximation. 
We index the kernel bandwidth $h$ by $n$ and let it decrease from $h_0 = \infty$ to $h_{N_h}$ as $n$ increases. Define the ABC bridge posterior as 
\be
   \pi_n(\theta) \equiv p_{ABC,n}(\theta|S(Y_o)) \propto p(\theta) \int K_{h_n}\big(S(Y)-S(Y_o)\big)p(Y|\theta) dY .
\ee
We drop the $ABC$ subscript from $\pi_n(\cdot)$ to simplify the notation and use $\mathbb{E}_{\pi_n}[\cdot]$ to denote expectations under the stage-$n$ bridge posterior. Because we also need to approximate the ABC likelihood function $p_{ABC,n}(S(Y_o)|\theta)$ from (\ref{eq:primer.lh}), 
we augment each particle with $Y^i_{1:M,n}$, a sequence of $M$ draws from $p(Y|\theta^i_n)$.
To determine the decreasing sequence $\{h_n\}_{n=0}^{N_h}$ adaptively, we define the ESS of the particle swarm $\{ \theta_n^i, Y^i_{1:M,n}, W_n^i \}_{i=1}^N$ as
\be
ESS\big( \{W_n^i \}_{i=1}^N \big) = \frac{N}{\frac{1}{N} \sum_{i=1}^N (W^i_n)^2}.
\ee

\begin{algo}[SMC-ABC Algorithm] \label{algo:smcabc.main} \hspace*{1cm}\\[-0ex]
	{\bf Inputs:} $p(\theta)$, $p(Y|\theta)$, $S(Y)$, $K_h(x)$, number of particles $N$, number of simulations per particle $M$, bandwidth floor $h_* \ge 0$, termination criterion, ESS reduction factor $\varsigma \in (0,1)$, resampling threshold $N_T$, number of MH steps $N_{MH}$, proposal density $q_n(\theta|\hat{\theta},\zeta_n)$.
	\begin{enumerate}
		\item {\bf Initialization.} ($n = 0$ and $h_{0} = \infty$.)
		Draw the initial particles as follows: for $i=1,\ldots,N$: $\theta^{i}_{0} \sim p(\theta)$, $Y^i_{m,0} \sim p(Y|\theta^i_0)$ for $m=1,\ldots,M$, and $W^{i}_{0} = 1$. We adopt the convention $K_{h_0}(\cdot) \equiv 1$, such that for $n=1$ the denominator of the incremental weight in (\ref{eq:smcabc.deftildew}) is equal to one.
		\item {\bf Recursion.} For $n=1,2,\ldots$ until termination:
		\begin{enumerate}
			\item {\bf Correction / Adaptive Tempering.} Define the incremental weights\footnote{For kernels with compact support the denominator of (\ref{eq:smcabc.deftildew}) can be equal to zero for some particles. This does not occur for the Gaussian kernel used in this paper.} 
			\be
			\tilde w_{n}^{i} = \frac{\frac{1}{M}\sum_{m=1}^M K_{h_n}\big(S(Y_{m,n-1}^i)-S(Y_o)\big)}{\frac{1}{M}\sum_{m=1}^M K_{h_{n-1}}\big(S(Y_{m,n-1}^i)-S(Y_o)\big)}
			\label{eq:smcabc.deftildew}
			\ee
			and the normalized weights
			\be
			\tilde{W}^{i}_{n} = \frac{\tilde w_n^{i} W^{i}_{n-1}}{\frac{1}{N} \sum_{j=1}^N \tilde w_n^{j} W^{j}_{n-1}}, \quad
			i = 1,\ldots,N.
			\label{eq:smcabc.deftildebigw}
			\ee					
			Determine $h_n$ by solving (we now make the dependence of $\tilde{W}^{i}_{n}$ on $h_n$ explicit in the notation)
			\[
			ESS \big( \{ \tilde{W}_n^i(h_n)\}_{i=1}^N \big) = \varsigma ESS \big( \{ W_{n-1}^i\}_{i=1}^N \big).
			\]
			If the solution is smaller than the bandwidth floor $h_*$, set $h_n = h_*$ and recompute $\tilde{w}_n^i$ and $\tilde{W}_n^i$ based on $h_n = h_*$.

			\item {\bf Selection.} If $ESS \big( \{ \tilde{W}_n^i(h_n)\}_{i=1}^N \big) < N_T$ then resample the swarm of particles, $\big\{\theta_{n-1}^i,Y^i_{1:M,n-1},\tilde{W}_n^i \big\}_{i=1}^N$, and denote the resampled particles by 
			$\big\{\hat{\theta}_n^i, \hat{Y}^i_{1:M,n}, W_n^i \big\}_{i=1}^N$, where $W_n^i=1$ for all $i$. Otherwise, set $\hat{\theta}^i_n = \theta^i_{n-1}$, $\hat{Y}^i_{1:M,n} = Y^i_{1:M,n-1}$, and $W_n^i = \tilde{W}_{n}^i$ for $i=1,\ldots,N$.
			
			\item {\bf Mutation.}  Propagate the particles $\big\{\hat{\theta}_n^i, \hat{Y}^i_{1:M,n} \big\}_{i=1}^N$ via $N_{MH}$
			steps of an MH algorithm with transition density  ${\cal K}_n(\theta, Y_{1:M}|\hat{\theta},\hat{Y}_{1:M}, \zeta_n)$ and
			invariant distribution $\bar{\pi}_n(\theta,Y_{1:M})$ defined in (\ref{eq:smcabc.extendedtarget}) below.  Denote the mutated particles by $\{ \theta_n^i, Y^i_{1:M,n}\}_{i=1}^N.$ The weights $\big\{  W_n^i \big\}_{i=1}^N$ remain unchanged.

			\item {\bf Termination.} If $h_n = h_*$ or if the termination criterion is satisfied, set $N_h = n$ and stop.
		\end{enumerate}
		An approximation of $\mathbb{E}_{\pi_n}[f(\theta)]$ is given by $\bar{f}_{n,N} = \frac{1}{N} \Sigma_{i=1}^N f(\theta_{n}^i) W^i_n$.
	\end{enumerate}
	
	\noindent {\bf Outputs:} $\big\{\theta_{N_h}^i, Y^i_{1:M,N_h}, W_{N_h}^i \big\}_{i=1}^N$.
\end{algo}

Algorithm~\ref{algo:smcabc.main} is an adaptive version of the generic SMC algorithm described in \cite{HerbstSchorfheide2015}. The key difference is that in (\ref{eq:smcabc.deftildew}) the tempered likelihood function is replaced by a Monte Carlo approximation of the ABC likelihood function. For draws $Y_m \overset{iid}{\sim} p(Y|\theta)$, $m=1,\ldots,M$, we have
\be
\frac{1}{M} \sum_{m=1}^M  K_{h_n}\big(S(Y_{m})-S(Y_o)\big)
\approx \int K_{h_n}\big(S(Y)-S(Y_o)\big) p(Y|\theta) dY. 
\label{eq:smcabc.abcobject}
\ee
For any $M$, the Monte Carlo average is an unbiased estimate of the ABC likelihood function $p_{ABC,n}(S(Y_o)|\theta)$. After a mutation step the simulations $Y^i_{1:M,n}$ associated with particle $i$ are no longer independent draws from $p(Y|\theta_n^i)$, because they survived an accept-reject step. Nonetheless, the algorithm is valid for any $M$, because it is a standard SMC sampler on the extended space $(\theta,Y_{1:M})$ with stage-$n$ target distribution
\be
\bar{\pi}_n(\theta,Y_{1:M}) \propto p(\theta) \left[ \prod_{m=1}^M p(Y_m|\theta) \right] \frac{1}{M} \sum_{m=1}^M K_{h_n}\big(S(Y_m)-S(Y_o)\big). 
\label{eq:smcabc.extendedtarget}
\ee
Integrating out $Y_{1:M}$ yields the ABC bridge posterior $\pi_n(\theta)$. The incremental weight in (\ref{eq:smcabc.deftildew}) is the ratio $\bar{\pi}_n/\bar{\pi}_{n-1}$ up to a constant that is identical for all particles. This is the pseudo-marginal argument of \cite{AndrieuRoberts2009}. Because $K_h(x) = h^{-n_s}K(x/h)$, the incremental weight contains the factor $(h_{n-1}/h_n)^{n_s}$ for $n>1$. This factor is the same for all particles and cancels in the normalized weights (\ref{eq:smcabc.deftildebigw}), as it does in the acceptance probability of the mutation step below. Thus, the algorithm can be implemented with the unnormalized kernel $K(x/h)$. The normalization only matters if the averages of the incremental weights, $\frac{1}{N} \Sigma_{i=1}^N \tilde{w}_n^i W_{n-1}^i$, are used to approximate the marginal data density.

The tempering schedule is determined adaptively by reducing the ESS to a fraction $\varsigma$ of its value in the previous stage. $N_T$ is the resampling threshold. If $N_T = N$, then the resampling step is executed at every stage. The recursion ends at stage $N_h$, and $h_{N_h}$ is the terminal bandwidth. We consider two versions of the termination step. In the first version we fix a bandwidth floor $h_* > 0$ and do not impose a further termination criterion. The algorithm then stops once the bandwidth reaches the floor and $h_{N_h} = h_*$. In the second version we set $h_* = 0$ and stop once the dispersion of the kernel evaluations across the $M$ simulations of a particle, averaged across particles, exceeds a threshold.\footnote{
	This criterion is evaluated after the mutation step, and the first stage at which the threshold is exceeded is the terminal stage.
}  
The criterion is defined in Section~\ref{subsec:smcabc.AR1}, where we also explain why the bandwidth cannot be driven to zero.\footnote{As a safeguard, our implementation also stops if the bandwidth remains unchanged for three consecutive stages.} We use the first version for Figure~\ref{fig:smcabc.postmeans} and the second version in Section~\ref{sec:numerics}.

%
%
%

\begin{algo}[Mutation for SMC-ABC] \label{algo:smcabc.mutation} \hspace*{1cm}\\[-0ex]
{\bf Inputs:} $\big\{\hat{\theta}_n^i, \hat{Y}^i_{1:M,n} \big\}_{i=1}^N$, $p(Y|\theta)$, $S(Y)$, $K_{h_n}(x)$, $q_n(\theta|\hat{\theta},\zeta_n)$. 

\noindent For $i=1,\ldots,N$:
\begin{enumerate}
	\item Generate a proposal $(\theta,Y_{1:M})$ by drawing $\theta$ from the density $q_n(\theta|\hat{\theta}^i_n,\zeta_n)$ and drawing $Y_{m}$ from the density $p(Y|\theta)$ for $m=1,\ldots,M$.
	\item Compute the acceptance probability
	\bea
	\lefteqn{ \varrho\big(\theta,Y_{1:M}|\hat{\theta}_n^i,\hat{Y}_{1:M,n}^i \big) } \\
	&=& \min \; \left\{ 1, \, 
	\frac{ \left( \frac{1}{M} \sum_{m=1}^M K_{h_n}\big(S(Y_{m})-S(Y_o)\big) \right) p(\theta) q_n(\hat{\theta}_n^i|\theta,\zeta_n)}{
		\left( \frac{1}{M} \sum_{m=1}^M K_{h_n}\big(S(\hat{Y}_{m,n}^i)-S(Y_o)\big) \right) p(\hat\theta_n^i) q_n(\theta|\hat{\theta}_n^i,\zeta_n)}
	\right\}. \nonumber
	\eea
	\item Set
	\be
	(\theta_n^i,Y_{1:M,n}^i) = \left\{ \begin{array}{ll} 
		(\theta,  Y_{1:M}) & \mbox{with prob.} \quad \varrho\big(\theta,Y_{1:M}|\hat{\theta}_n^i,\hat{Y}_{1:M,n}^i \big) \\
		(\hat{\theta}_n^i,\hat{Y}_{1:M,n}^i ) & \mbox{with prob.} \quad 1 - \varrho\big(\theta,Y_{1:M}|\hat{\theta}_n^i,\hat{Y}_{1:M,n}^i \big)
		\end{array} \right. .
	\ee 
\end{enumerate}

\noindent {\bf Outputs:} $\big\{\theta_n^i, Y^i_{1:M,n} \big\}_{i=1}^N$. 

\end{algo} 

The proposal density $q_n(\theta|\hat{\theta},\zeta_n)$ depends on tuning parameters $\zeta_n$ that can be determined adaptively based on the approximation of the stage-$n$ ABC posterior obtained in the correction step. In the numerical illustrations below we use a random walk proposal, and $\zeta_n$ comprises a covariance matrix computed from $\{ \theta^i_{n-1},\tilde{W}_n^i\}$ and a scaling parameter that is chosen to target a desired acceptance rate based on the realized acceptance rates in previous stages.
By repeating the steps of Algorithm~\ref{algo:smcabc.mutation} $N_{MH}$ times, one can increase the probability that particle values change and reduce the Monte Carlo approximation error of the SMC algorithm. The cost is that the computational time for the mutation step grows linearly with $N_{MH}$. 

The SMC-ABC algorithm is closely related to SMC samplers for nonlinear state-space models in which the likelihood function is replaced by a particle-filter approximation, e.g. the SMC$^2$ algorithm of \cite{ChopinJacobPapas2013} and the density-tempered version of \cite{DuanFulop2015}. In both cases the likelihood is an integral over latent variables that cannot be evaluated: over the latent states in the state-space model, and over the simulated data $Y$ in the ABC likelihood (\ref{eq:primer.lh}). In both cases the integral is replaced by a Monte Carlo average that is an unbiased estimate of the likelihood for each $\theta$: the particle-filter estimate $\hat{p}(Y_o|\theta)$, and the kernel average in (\ref{eq:smcabc.abcobject}). Finally, in both cases the random numbers used to form the estimate are treated as part of the particle. The sampler then operates on an extended state space, and the resulting marginal distribution for $\theta$ is the intended posterior for any number of simulations $M$, not only in the limit $M \longrightarrow \infty$. The mutation step in Algorithm~\ref{algo:smcabc.mutation} is a pseudo-marginal MH step in the sense of \cite{AndrieuRoberts2009}, of which the particle marginal MH algorithm of \cite{AndrieuDoucetHolenstein2010} is the special case in which the likelihood estimate is generated by a particle filter: a new $\theta$ is proposed jointly with a fresh set of simulations, and the likelihood estimate of the current particle is carried along rather than recomputed.

The analogy can be made exact. The ABC likelihood (\ref{eq:primer.lh}) is the likelihood of a model in which the statistic is observed with error, $S(Y_o)=S(Y)+\eta$, where $\eta$ has density $K_h$ and the bandwidth $h$ plays the role of a measurement-error standard deviation. The kernel average is then a bootstrap particle filter for a single observation: the ``states'' $Y_m$ are simulated from the model without regard to the data and are weighted by the ``measurement density'' $K_h$. For a Gaussian kernel, lowering the bandwidth from $h_{n-1}$ to $h_n$ is the same as raising the measurement density to a higher power. Thus, the bandwidth schedule $\{h_n\}$ is a tempering schedule applied to the measurement density inside the integral, similar to the inflation of the measurement error variance in the tempered particle filter of \cite{HerbstSchorfheide2019}.

There are two differences. First, the targets differ. A particle filter delivers an unbiased estimate of the full-information likelihood $p(Y_o|\theta)$, whereas SMC-ABC targets the limited-information likelihood of $S(Y_o)$, smoothed by the kernel. Second, the particle filter exploits the recursive structure of the model: by resampling the latent states period by period, it keeps the simulated trajectories close to the data. ABC simulates entire trajectories unconditionally and discards those whose statistics are far from $S(Y_o)$. As a result, the variance of the ABC likelihood estimate relative to its squared mean grows at rate $h^{-n_s}$ as the bandwidth shrinks, which is the instability documented in Figure~\ref{fig:smcabc.stability} below. Consequently, $h_n$ cannot be driven to zero. The advantage of ABC is that it requires only the ability to simulate from the model. It does not require a measurement density that can be evaluated, which is absent in DSGE models without measurement errors.

\subsection{SMC-ABC for an AR(1) Model}
\label{subsec:smcabc.AR1}

We provide a numerical illustration of the ABC posterior and the SMC-ABC sampler using a one-parameter AR(1) model:
\be
    y_t =  \theta y_{t-1} + u_t, \quad u_t \overset{iid}{\sim} {\cal N}(0,1).
    \label{eq:smcabc.dgp}
\ee
We consider two values for $\theta \in \{0.75, 0.95\}$ and initialize the AR(1) process at $y_0=0$ when simulating data $Y_o$ and $Y$. 
Our prior for $\theta$ is ${\cal N}(0,1)$, truncated to $|\theta| < 0.99$. 

\noindent {\bf Likelihood and Posterior From a Single Run.} Define $S(Y)=\hat\theta$ as the ordinary least squares (OLS) estimator of $\theta$ in (\ref{eq:smcabc.dgp}), which is also the maximum likelihood estimator (MLE) conditional on $y_0$:
\be
   S(Y) = \hat{\theta} = \frac{ \frac{1}{T} \sum_{t=1}^T y_t y_{t-1} }{\frac{1}{T} \sum_{t=1}^T y_{t-1}^2}.
\ee
Thus, the ABC likelihood in (\ref{eq:primer.lh}) can be written as
\be
   p_{ABC}(\hat{\theta}_o|\theta) = \int K_h\big(\hat{\theta}-\hat{\theta}_o\big) p(\hat{\theta}|\theta) d \hat{\theta},
\ee
where $p(\hat{\theta}|\theta)$ is the sampling distribution of $\hat{\theta}$ in the AR(1) model (\ref{eq:smcabc.dgp}). As in the location model example from Section~\ref{sec:primer}, we use a ${\cal N}(0,h^2)$ kernel $K_h(\cdot)$. For comparison, we approximate the sampling distribution of $\hat{\theta}$ by a Normal distribution with a variance that is evaluated at the observed data:
\be
    \hat{\theta}|\theta \overset{approx}{\sim} {\cal N}\left(\theta, \frac{1}{\sum_{t=1}^T y_{t-1,o}^2} \right), \quad
    p_{ABC,\infty}(\hat{\theta}_o|\theta)
    \propto \exp \left\{ - \frac{(\hat{\theta}_o-\theta)^2}{2\big( h^2 + (\sum_{t=1}^T y_{t-1,o}^2)^{-1} \big)}   \right\}. 
    \label{eq:smcabc.pinfty}
\ee
We denote the density of the Normal approximation by $p_\infty(\hat{\theta}|\theta)$. Evaluated at $\hat{\theta}=\hat{\theta}_o$ and viewed as a function of $\theta$, it is proportional to the exact likelihood function $p(Y_o|\theta)$, conditional on $y_0$. The function $p_{ABC,\infty}(\hat{\theta}_o|\theta)$ is obtained by convolving $p_\infty(\hat{\theta}|\theta)$ with the kernel. As an approximation of the sampling distribution of $\hat{\theta}$, the density $p_\infty(\hat{\theta}|\theta)$ does not account for the randomness in the denominator of the sample statistic $S(Y) = \hat{\theta}$, nor does it capture the unit-root type behavior as $\theta$ approaches one.  

\begin{figure}[t!]
	\caption{AR(1) Model: ABC Likelihood Function}
	\label{fig:smcabc.abclh}
	\begin{center}
		\begin{tabular}{cc}
			(a) $\theta=0.75$ & (b) $\theta=0.95$ \\ 
			\includegraphics[width=0.45\textwidth, clip]{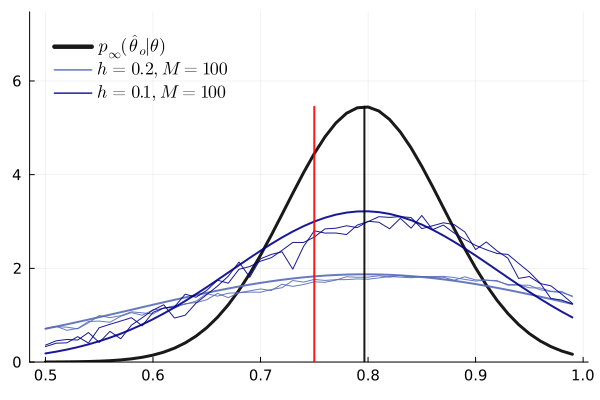} &
			\includegraphics[width=0.45\textwidth, clip]{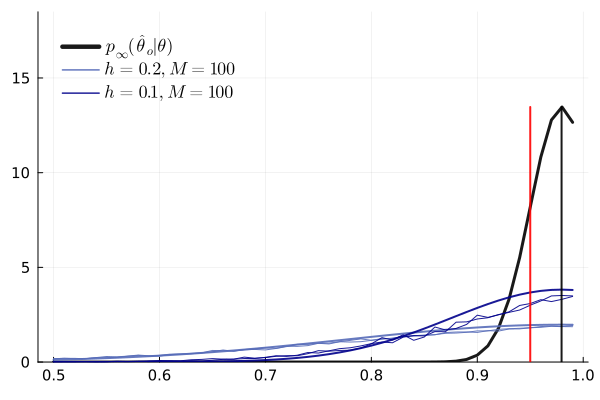}
		\end{tabular}
	\end{center}
	{\footnotesize {\em Notes}: The sample size is $T=50$. The figure shows: the maximum of the exact likelihood function (vertical black line), the true parameter value (vertical red line), $p_\infty(\hat{\theta}_o|\theta)$ (black line),  $p_{ABC,\infty}(\hat{\theta}_o|\theta)$ for $h=0.2$ and $h=0.1$ (thick blue lines), and Monte Carlo approximations of $p_{ABC}(\hat{\theta}_o|\theta)$ based on $M=100$ simulations (blue hairlines).
	}\setlength{\baselineskip}{4mm}
\end{figure}

Figure~\ref{fig:smcabc.abclh} provides an illustration for a single sample $Y_o$ of length $T=50$. We overlay the exact likelihood function $p_\infty(\hat{\theta}_o|\theta)$, the approximate ABC likelihood functions $p_{ABC,\infty}(\hat{\theta}_o|\theta)$ for $h \in \{0.1,0.2\}$, and Monte Carlo approximations of $p_{ABC}(\hat{\theta}_o|\theta)$,  which are constructed as in \ref{eq:smcabc.abcobject} with $M=100$ simulations. In the left panel we set $\theta = 0.75$, which implies that the Normal approximation of the sampling distribution of $\hat{\theta}$ is fairly accurate. In the right panel, we set $\theta = 0.95$, which results in a left-skewed small-sample distribution for $T=50$. 


As can be seen from (\ref{eq:smcabc.pinfty}) the approximate ABC likelihood is more diffuse and thus less informative than the exact likelihood $p_\infty(\hat{\theta}_o|\theta)$ because of the presence of the $h^2$ term, which is more pronounced at $h=0.2$ than $h=0.1$. The Monte Carlo approximation of the ABC likelihood function is left-skewed compared to the asymptotic Normal form due to the skewness in the small-sample distribution of the OLS estimator $\hat{\theta}$. Also, it is jagged because the random seed when sampling from $p(Y|\theta)$ is not fixed. As in particle MCMC algorithms, fresh random numbers are drawn for each $\theta$, because the validity of the sampler rests on the likelihood estimate being unbiased for each $\theta$ and not on being a smooth function of $\theta$ (see \citealp{AndrieuDoucetHolenstein2010} and \citealp{FluryShephard2011}).

\begin{figure}[t!]
	\caption{AR(1) Model: Posterior Means Across Repeated SMC-ABC Runs}
	\label{fig:smcabc.postmeans}	
	\begin{center}
	    \begin{tabular}{cc} 
	    	(a) $\theta=0.75$, $T=50$ & 
	    	(b) $\theta=0.75$, $T=100$ \\	
			\includegraphics[width=0.45\textwidth, clip]{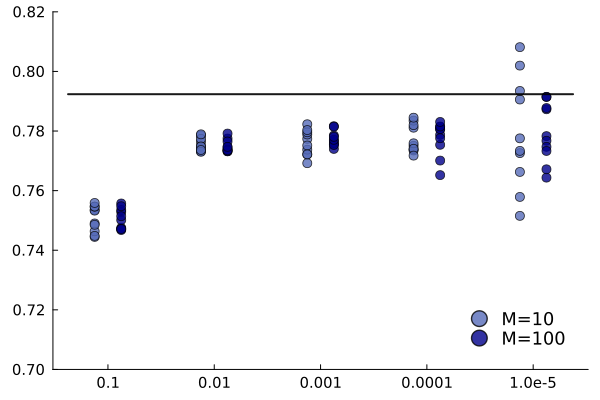} &
			\includegraphics[width=0.45\textwidth, clip]{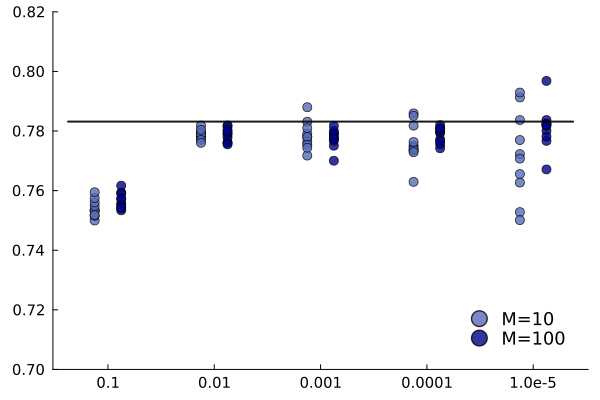}
		\end{tabular} 
	\end{center}
	{\footnotesize {\em Notes}: The figure shows SMC-ABC posterior mean estimates of $\theta$ across repeated runs of Algorithm~\ref{algo:smcabc.main} as a function of the terminal bandwidth $h_*$.  Configuration: $M \in \{10, 100\}$, Gaussian kernel, $N=1{,}000$, $\varsigma=0.95$, $N_{MH}=1$. The solid horizontal line indicates the exact posterior mean.}\setlength{\baselineskip}{4mm}
\end{figure}

\noindent {\bf Posterior Means Across Repeated SMC-ABC Runs.} Figure~\ref{fig:smcabc.postmeans} shows posterior means computed across ten runs of Algorithm~\ref{algo:smcabc.main} for different values of the terminal bandwidth $h_*$. We consider $\theta = 0.75$ with $T=50$ (left panel) and $T=100$ (right panel). A few observations stand out. First, increasing the number of simulations from $p(Y|\theta)$ from $M=10$ to $M=100$ reduces the variability of posterior mean approximations across runs. Second, lowering the terminal bandwidth $h_*$ from 0.1 to 0.01 brings the ABC posterior mean closer to the exact posterior mean, which is represented by the horizontal lines. Third, increasing the sample size from $T=50$ to $T=100$ brings the ABC posterior mean closer to the exact posterior mean. Thereby, for a fixed bandwidth, the distortion generated by the kernel does not vanish as $T$ increases, but the discrepancy between the sampling density $p(\hat{\theta}_o|\theta)$, to which the ABC likelihood converges as $h \longrightarrow 0$, and the exact likelihood function becomes smaller. Fourth, reducing $h_*$ below $10^{-4}$ drastically increases the variability across repetitions of Algorithm~\ref{algo:smcabc.main}. 

\begin{figure}[t!]
	\caption{AR(1) Model: Effect of $h_*$ on Posterior Mean and Average Kernel Variance} 
	\label{fig:smcabc.stability}
	\begin{center}
		\begin{tabular}{cc} 
		(a) $\hat\mean_{ABC}[\theta|\hat{\theta}_o]$ &
		(b) $\frac{1}{N}\sum_{i=1}^N W_n^i V^i_n$ \\
		\includegraphics[width=0.45\textwidth, clip]{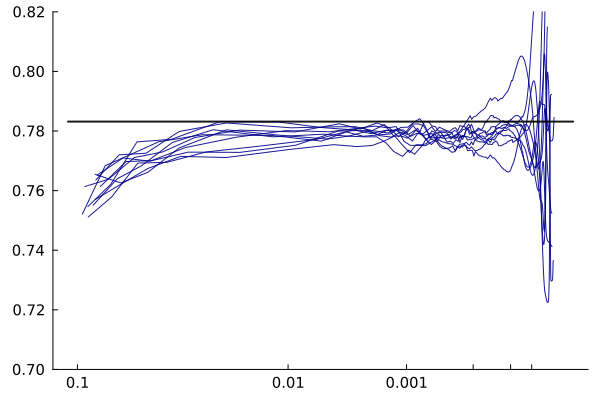} &
		\includegraphics[width=0.45\textwidth, clip]{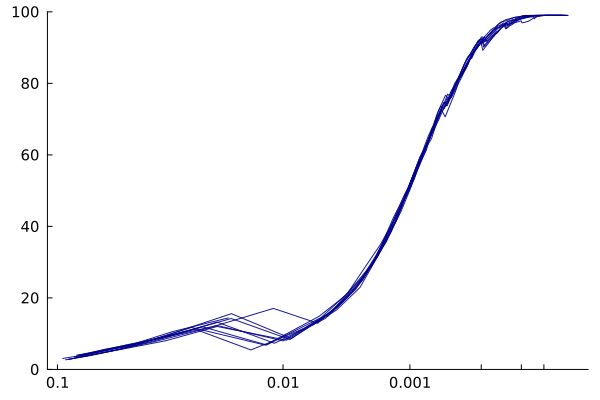}
		\end{tabular}
	\end{center}
	{\footnotesize {\em Notes}: $\hat\mean_{ABC}[\theta|\hat{\theta}_o]$ is the Monte Carlo approximation of the expected value of $\theta$ under the ABC posterior. Each hairline corresponds to a run of Algorithm~\ref{algo:smcabc.main}. Configuration: $M=100$, $N=1{,}000$, $\varsigma=0.95$, $N_{MH}=1$. The solid horizontal line in Panel (a) indicates the exact posterior mean. Panel (b) is generated by setting the weights $W_n^i=1$.}\setlength{\baselineskip}{4mm}
\end{figure}

This last point is also visible in panel (a) of Figure~\ref{fig:smcabc.stability}, which provides similar information to Panel (b) of Figure~\ref{fig:smcabc.postmeans}. Each hairline corresponds to a run of Algorithm~\ref{algo:smcabc.main} and traces the ABC posterior mean approximation as a function of the terminal bandwidth $h_*$. In Panel (b) of Figure~\ref{fig:smcabc.stability} we measure the stability of the likelihood approximation. For particle $i$ at stage $n$, define the normalized kernel evaluations
\be
V^i_n = \frac{1}{M} \sum_{m=1}^M \big( \tilde{K}^i_{m,n} - 1 \big)^2 \; , \quad \tilde{K}^i_{m,n} = \frac{K_{h_n}\big(S(Y^i_{m,n}) - S(Y_o)\big)}{\frac{1}{M} \sum_{l=1}^M K_{h_n}\big(S(Y^i_{l,n}) - S(Y_o)\big)} .
\label{eq:smcabc.KernelVarAcrossSim}
\ee
%
%
%
By construction the $\tilde{K}^i_{m,n}$ average to one across the $M$ simulations of particle $i$, such that $V^i_n$ is the squared coefficient of variation of the kernel evaluations. It does not depend on the scale of the kernel and is comparable across bandwidths. Moreover, $V^i_n/M$ approximates the variance of the log of the ABC likelihood estimate for particle $i$, and $M/(1+V^i_n)$ is the effective number of simulations that determine it. If all simulations are equally close to $\hat{\theta}_o$ then $V^i_n=0$. If a single simulation receives all the weight then $V^i_n=M-1$. Panel (b) of Figure~\ref{fig:smcabc.stability} plots the average of $V^i_n$ across particles 
\[
   \frac{1}{N}\sum_{i=1}^N W_n^i V^i_n,
\]
with equal weights $W_n^i=1$, as a function of the bandwidth for each of the SMC-ABC runs. The variance grows drastically between $h_* = 10^{-2}$ and $h_* = 10^{-4}$. Thus, if the bandwidth becomes too small, it becomes very unlikely to simulate trajectories with a $\hat{\theta}$ that is close to the observed $\hat{\theta}_o$. This makes the Monte Carlo approximation unstable, and the only remedy is to increase $M$, which comes at the cost of computational time. This motivates the second version of the termination step in Algorithm~\ref{algo:smcabc.main}: the algorithm stops once the weighted average of $V^i_n$ across particles exceeds $SR \cdot M$, where $SR$ is the stopping rule threshold. For instance, $SR=0.2$ corresponds to roughly five effective simulations per particle and a standard deviation of the log likelihood estimate of approximately 0.45. This is conservative relative to the particle MCMC literature, which recommends a standard deviation between 1.0 and 1.7, depending on the efficiency of the underlying MH sampler (see \citealp{PittSilvaGiordaniKohn2012} and \citealp{DoucetPittDeligiannidisKohn2015}). These recommendations are derived under the assumption that the error of the log likelihood estimate is normally distributed. We regard them as a rough benchmark since this is at best a rough approximation if only a handful of simulations contribute to the kernel average. \cite{DelMoralDoucetJasra2012} instead stop once the acceptance rate of the mutation step falls below 1.5\%, thus reacting to the same deterioration of the likelihood approximation, but only indirectly.





\noindent {\bf Estimating Multiple Parameters.} Suppose we also estimate an intercept and an innovation variance for the AR(1) model. This requires a multi-dimensional statistic $S(Y)$, which could be the MLE of the AR(1) parameters or some other set of moments that are rich enough to identify the parameter vector $\theta$. Moreover, a weight matrix is needed to weight the discrepancies between the elements of $\hat{\theta}_o = S(Y_o)$ and the simulated statistics $S(Y^i_{m,n})$. We discuss how to construct such a weight matrix in the context of our DSGE model estimation. 

%
%
%
%

\noindent {\bf Summary.} The ABC likelihood function is fundamentally a different object from the true likelihood function. First, it is a limited-information likelihood because of the use of $S(Y_o)$ instead of $Y_o$. This aspect does not fully come to bear in the AR(1) illustration because $\hat{\theta}$ is an asymptotically sufficient statistic if the innovation variance is known. In finite samples the sufficient statistic is the pair $(\hat{\theta},\sum_{t=1}^T y_{t-1}^2)$, but in the stationary case the loss of information from conditioning on $\hat{\theta}_o$ alone vanishes as the sample size $T$ increases. Second, even if there is no loss of information from using $S(Y_o)$ instead of $Y_o$, the presence of the bandwidth parameter $h$ makes the ABC likelihood function more diffuse. It could be interpreted as a measurement error in the sample statistic $S(Y_o)$. Computational considerations prevent us from driving $h$ to zero.

\section{An Irreversible Investment Model and Its Solution}
\label{sec:DSGE}

We now apply the SMC-ABC algorithm to a small-scale nonlinear DSGE model. We consider a model with irreversible investment, in which gross investment cannot be negative. Section~\ref{subsec:dsge.model} describes the model and its optimality conditions. Section~\ref{subsec:dsge.solution} constructs a neural network surrogate for the model solution, because the SMC-ABC algorithm has to simulate the model at many different parameter values. The steady state and the log-linear approximation are derived in Appendix~\ref{appsec:DSGE}, and details on the computation and the accuracy of the surrogate are provided in Appendix~\ref{appsec:DEQN}.

\subsection{Model Description}
\label{subsec:dsge.model}

A social planner chooses consumption and capital to maximize the expected sum of discounted utility given by
\be
\max_{C_{t},K_{t+1}} \mathbb{E}_{0}\sum_{t=0}^{\infty }\beta^{t} b_t \frac{C_t^{1-\tau }-1}{1-\tau },
\ee
subject to the resource constraint
\be
C_{t}=A_{t}K_{t}^\alpha+(1-\delta )K_{t}-K_{t+1}\text{ }\left( \text{multiplier }%
\beta^{t} b_t\mu _{t}\right)
\ee
and the irreversibility condition
\be
K_{t+1}-(1-\delta )K_{t}\geq 0\text{ }\left( \text{multiplier }\beta^{t}b_t\lambda _{t}\right).
\ee
$A_t$ is an exogenous productivity process and $b_t$ is an (intertemporal) preference shifter. Define $d_t = b_t/b_{t-1}$. We assume that the exogenous shock processes evolve according to
\begin{eqnarray}
	\ln A_t &=& \ln A_* + \hat{a}_t, \quad \hat{a}_t = \rho_a \hat{a}_{t-1} + \sigma_a \epsilon_{a,t}, \\
	\ln d_t &=& \hat{d}_t, \quad  \hat{d}_t = \rho_d \hat{d}_{t-1} + \sigma_d \epsilon_{d,t}. \nonumber 
\end{eqnarray}
The innovations $\epsilon_{a,t}$ and $\epsilon_{d,t}$ are independent of each other and across time, with $\epsilon_{a,t}, \epsilon_{d,t} \sim {\cal N}(0,1)$.

The state vector for the planner's dynamic programming problem is $s = (K,\hat{a},\hat{d})$. Dropping the $t$ subscripts, the solution to the planner's problem is given by functions
\[
  C(s), \quad K^{\prime }(s), \quad \mbox{and} \quad \lambda(s)
\]
that satisfy the Kuhn-Tucker conditions and the resource constraint:
\begin{eqnarray}
	0&=& -C^{-\tau}(s) + \lambda(s) \label{eq:dsge.equilibrium} \\
	&& + \beta \mathbb{E}_{s^{\prime}|s}\bigg\{ \exp(\hat{d}')C^{-\tau}(s') 
	\left[\alpha A_* \exp(\hat{a}') (K^{\prime })^{\alpha-1} + 1-\delta \right] - \exp(\hat{d}') \lambda (s')(1-\delta) \bigg\}  \nonumber \\
	0 &=& \lambda (s) \big[ K'(s) - (1-\delta)K\big], \quad \lambda(s) \ge 0, \quad K'(s) - (1-\delta)K \ge 0  \nonumber \\
	0 &=& A_* \exp(\hat{a}) K^\alpha + (1-\delta)K-C(s) - K'(s), \nonumber 
\end{eqnarray}
where $s'=(K',\hat{a}',\hat{d}')$. We can define aggregate output and gross investment as
\be
{\cal Y}(s) = A_* \exp(\hat{a}) K^\alpha \quad \mbox{and} \quad I(s) = K'(s) + (\delta - 1)K,
\ee
respectively. In Appendix~\ref{appsec:DSGE} we provide formulas for the steady state and the log-linear dynamics under the assumption that the irreversibility constraint does not bind. 

\subsection{Model Solution}
\label{subsec:dsge.solution}

We construct a neural network surrogate for the global model solution by treating the structural parameters as pseudo states in a deep equilibrium net. Below we motivate this approach, specify its components and validation for the irreversible investment model, and describe its integration into the SMC-ABC sampler. 

\noindent {\bf Why a Surrogate?} Algorithms~\ref{algo:smcabc.main} and~\ref{algo:smcabc.mutation} simulate the model at every proposed parameter value $\theta$. The $M$ simulations at a proposal share one set of decision rules, but a new value of the structural parameters generally requires a new solution of the model. This has to be a global, nonlinear solution, because the log-linear approximation in Appendix~\ref{appsubsec:DSGE.loglin} ignores the irreversibility constraint. A single mutation step with $N=1{,}000$ particles would require up to 1,000 such solutions, which is computationally very costly.

We avoid this cost by replacing the numerical solver with a surrogate that maps states and structural parameters directly into decision rules. We train this approximation once, prior to estimation, over a bounded parameter domain. The solution cost is thereby amortized: the SMC-ABC sampler evaluates the surrogate directly and never re-solves the model.

The resulting reduction in run time is substantial. On a standard laptop, training the surrogate takes on the order of an hour, which can be reduced to minutes with more efficient training procedures \citep{ScheideggerSurbek2026}. Afterward, obtaining the decision rules at a proposed parameter value reduces to a forward pass of the network and takes milliseconds, leaving path simulation and the computation of $S(Y)$ as the main cost per proposal. Because training is performed once offline, the same surrogate can be reused across data sets, target statistics, and sampler configurations.

The idea of solving a model once for all parameter values goes back to \cite{Norets2012}, who applies it to dynamic discrete choice models. \cite{ScheideggerBilionis2019} use it for the global solution of dynamic stochastic economies. Similar surrogates have been used for uncertainty quantification \citep{FriedlKublerScheideggerUsui2023}, the design of optimal carbon taxes \citep{KublerScheideggerSurbek2027}, option pricing \citep{ChenDidisheimScheidegger2026}, and the estimation of nonlinear heterogeneous-agent models \citep{KaseMelosiRottner2027}.

\noindent {\bf Deep Equilibrium Nets.} We solve the model with a DEQN; see \cite{AzinovicGaegaufScheidegger2022}.\footnote{For more details on solving dynamic models with deep learning, see the textbook by \cite{Scheidegger2026} and the survey by \cite{FernandezVillaverdeNunoPerla2026}.} To describe the method in general terms, let $s$ be the state of an economy. It collects endogenous states, such as capital, and exogenous states, such as productivity. The decision rules ${\cal P}(s)$ map the state into the choices and the Lagrange multipliers of the economy, and $\epsilon'$ is the vector of next-period innovations. Apart from a transversality condition, the equilibrium is characterized by
\be
	\mathbb{E}\big[ {\cal R}\big(s,s',{\cal P}(s),{\cal P}(s')\big) \, \big| \, s \big] = 0, \quad s' = {\cal F}\big(s,{\cal P}(s),\epsilon'\big) \quad \mbox{for all } s,
	\label{eq:DEQN.equilibrium}
\ee
where ${\cal R}(\cdot)$ stacks the equilibrium conditions, see (\ref{eq:dsge.equilibrium}) above, and ${\cal F}(\cdot)$ is the law of motion of the vector of state variables $s$. A DEQN approximates the decision rules by
\be
	{\cal P}(s) \approx {\cal P}_\phi(s) = {\cal H}\big(s, {\cal N}_\phi(s) \big),
	\label{eq:DEQN.network}
\ee
where ${\cal N}_\phi$ is a neural network with weights $\phi$ that takes the state as input, and ${\cal H}$ is a mapping without trainable weights that transforms the network output into the decision rules while enforcing domain restrictions, such as positive consumption. Let $\ell_i(s;\phi)$ be the error in equilibrium condition $i$, in unit-free form, if ${\cal P}_\phi$ is used in the current and in the next period. The weights $\phi$ minimize the loss function
\be
	{\cal L}(\phi) = \sum_{i} {\cal L}_i(\phi), \quad 
	{\cal L}_i(\phi) = \frac{1}{|{\cal B}|} \sum_{s \in {\cal B}} \omega_i(s) \, \ell_i(s;\phi)^2,
	\label{eq:DEQN.loss}
\ee
where ${\cal B}$ is a set of states and $\omega_i(s) > 0$ is a weight. Training does not require pre-computed solutions because the errors $\ell_i$ can be evaluated directly for any $\phi$. It alternates among three steps: simulating the economy under the current decision rules ${\cal P}_\phi$ to obtain ${\cal B}$, evaluating the loss, and updating $\phi$ to reduce it. As a result, the approximation is most accurate in the region of the state space where the economy spends most of its time. Related simulation-based methods are discussed in \cite{MaliarMaliarWinant2021}.

\begin{table}[t!]
	\caption{Parameter Bounds for Domain ${\cal D}$}
	\label{tab:DSGE.bounds}
	\begin{center}
		\begin{tabular}{lcc} \hline \hline
			Parameter & Lower Bound & Upper Bound \\ \hline 
			$\alpha$ & 0.20 & 0.70 \\
			$\delta$ & 0.01  & 0.10 \\
			$\tau$   & 0.90 & 4.00 \\ 
			$\rho_a$ & 0.20 & 0.90 \\
			$\rho_d$ & 0.20 & 0.90 \\ \hline
		\end{tabular}	
	\end{center}
\end{table}

\noindent {\bf State and Law of Motion.} We append the parameters that affect the decision rules to the economic state $s$ and define the extended state
\be
	\tilde{s} = (s,\vartheta), \quad \vartheta = (\alpha,\delta,\tau,\rho_a,\rho_d)
	\label{eq:DSGE.state}
\ee
and denote the domain of $\vartheta$ by ${\cal D}$. The domain is a box, ${\cal D} = [\underline{\vartheta},\overline{\vartheta}]$, and the bounds are listed in Table~\ref{tab:DSGE.bounds}. Written out, $\tilde{s} = (K,\hat{a},\hat{d},\alpha,\delta,\tau,\rho_a,\rho_d)$ has eight elements: one endogenous state, two exogenous states, and five parameters. The law of motion $\tilde{s}' = {\cal F}(\tilde{s},{\cal P}(\tilde{s}),\epsilon')$ is
\begin{eqnarray}
	K' &=& (1-\delta)K + {\cal Y}(\tilde{s}) - C(\tilde{s}), \label{eq:DSGE.transition} \\
	\hat{a}' &=& \rho_a \hat{a} + \sigma_a \epsilon_a', \quad \hat{d}' \; = \; \rho_d \hat{d} + \sigma_d \epsilon_d', \quad \vartheta' \; = \; \vartheta. \nonumber
\end{eqnarray}
The elements of $\vartheta$ act as pseudo states: they vary across simulated paths but remain fixed and known to the planner along each path. A single set of decision rules thus solves the model for every $\vartheta \in {\cal D}$.

The scale of the economy is determined by the level of total factor productivity $A_*$, but the decision rules are unaffected by $A_*$, except for the factor of proportionality $A_{*}^{1/(1-\alpha)}$. Hence, $A_*$ is excluded from the pseudo states $\vartheta$. Because for the estimation it is convenient to express the model in terms of ${\cal Y}_*$ rather than $A_*$, where ${\cal Y}_*$ is the steady-state output in the absence of the irreversibility constraint, we solve the model for ${\cal Y}_* = 1$ and then rescale the decision rules to generate model solutions for ${\cal Y}_* \not=1$. Let $y_* = \ln {\cal Y}_*$. Any parameter vector $\theta \in \Theta$ that we estimate with SMC-ABC is a subset of $(\vartheta,y_*)$, and the elements of $\vartheta$ that are not estimated are held at their calibrated values. 


\noindent {\bf Sampling the Pseudo States.} Including pseudo states modifies only the simulation step of the training loop. Instead of simulating a single economy, we simulate 512 parameter vectors in parallel: the 32 vertices of ${\cal D}$ and 480 independent draws from the uniform distribution on ${\cal D}$. For each parameter vector we simulate the state $s$ forward under the current decision rules, holding $\vartheta$ fixed, and collect the visited values of $\tilde{s}=(s,\vartheta)$ in ${\cal B}$. We repeat this simulation after every few weight updates, replacing one-quarter of the uniform draws each time so that the network is trained on more than 77,000 distinct parameter vectors overall. The vertices are retained throughout because the approximation tends to be least accurate near the boundary of the domain. Because the decision rules vary smoothly with $\vartheta$, nearby parameter values yield similar solutions and the network learns them jointly.

No parameter draws have to be discarded because the model has a well-defined solution for every $\vartheta \in {\cal D}$. This is not guaranteed for arbitrary parameter values. The preference shifter $b_t$ is the product of the growth rates $d_1,\ldots,d_t$, and its expected value grows in the long run at the rate $\exp\big(\sigma_d^2/[2(1-\rho_d)^2]\big)$. Expected utility is finite only if discounting dominates this growth,
\be
	\beta \exp \left( \frac{\sigma_d^2}{2(1-\rho_d)^2} \right) < 1;
	\label{eq:DSGE.wellposed}
\ee
see \cite{ScheideggerSurbek2026}. For $\beta=0.99$ and $\sigma_d=0.01$, which we hold fixed, the condition is satisfied if $\rho_d < 0.929$. The upper bound of $\rho_d$ in ${\cal D}$ is 0.90, at which the left-hand side of (\ref{eq:DSGE.wellposed}) equals 0.995. The surrogate is also never evaluated outside ${\cal D}$: the prior distribution in Section~\ref{sec:numerics} puts no mass outside the bounds, and out-of-bounds proposals are rejected before the surrogate is evaluated. If $\sigma_d$ were estimated or the upper bound of $\rho_d$ raised, the parameter values that violate (\ref{eq:DSGE.wellposed}) would have to be excluded from the training sample and from the prior.

\noindent {\bf Decision Rules.} The decision rules that we approximate are the functions $C$, $K'$, and $\lambda$ of Section~\ref{subsec:dsge.model} and investment $I$, now as functions of the extended state:
\[
	{\cal P}(\tilde{s}) = \big( C(\tilde{s}), \, I(\tilde{s}), \, K'(\tilde{s}), \, \lambda(\tilde{s}) \big).
\]
Rather than approximating these four functions separately, the neural network produces a single output that determines desired consumption $\tilde{C}_\phi(\tilde{s}) > 0$, from which the four decision rules follow in closed form. At a solution, desired consumption is the level at which marginal utility equals the discounted expected marginal value of capital. Because $I = {\cal Y} - C$, the irreversibility constraint is equivalent to $C \le {\cal Y}$. The decision rules ${\cal P}_\phi = (C_\phi, I_\phi, K'_\phi, \lambda_\phi)$ are 
\begin{equation} \label{eq:DSGE.desiredC}
	\begin{aligned}
		C_\phi(\tilde{s}) &= \min \big\{ \tilde{C}_\phi(\tilde{s}), \, {\cal Y}(\tilde{s}) \big\}, & \quad
		I_\phi(\tilde{s}) &= {\cal Y}(\tilde{s}) - C_\phi(\tilde{s}), \\
		K'_\phi(\tilde{s}) &= (1-\delta)K + I_\phi(\tilde{s}), & \quad
		\lambda_\phi(\tilde{s}) &= C_\phi(\tilde{s})^{-\tau} - \tilde{C}_\phi(\tilde{s})^{-\tau}.
	\end{aligned}
\end{equation}
If $\tilde{C}_\phi < {\cal Y}$, then the constraint is slack, $I_\phi > 0$, and $\lambda_\phi=0$. If $\tilde{C}_\phi > {\cal Y}$, then the constraint binds, $I_\phi = 0$, and $\lambda_\phi>0$. If $\tilde{C}_\phi = {\cal Y}$, then $I_\phi = \lambda_\phi = 0$. The mapping from the output of the network into the decision rules in (\ref{eq:DSGE.desiredC}) is the function ${\cal H}$ of (\ref{eq:DEQN.network}).

\noindent {\bf Loss Components.} Using (\ref{eq:DSGE.desiredC}) to substitute for $\lambda_\phi$, the discounted expected marginal value of capital can be written as\footnote{We use a monomial quadrature rule of degree three to evaluate the expectation. It has four equally weighted nodes: $(\epsilon_a',\epsilon_d') \in \{ (\pm\sqrt{2},0), \, (0,\pm\sqrt{2}) \}$. See the supplementary material of \cite{JuddMaliarMaliar2011}.}
\be
	V_\phi(\tilde{s}) = \beta \, \mathbb{E} \Big[ \exp(\hat{d}') \Big\{ C_\phi(\tilde{s}')^{-\tau} \alpha A_* \exp(\hat{a}') \big(K'_\phi(\tilde{s})\big)^{\alpha-1} + (1-\delta) \tilde{C}_\phi(\tilde{s}')^{-\tau} \Big\} \, \Big| \, \tilde{s} \Big].
	\label{eq:DSGE.V}
\ee
The first term in curly brackets depends on actual consumption in the next period and the second term on desired consumption, because $C_\phi(\tilde{s}')^{-\tau} - \lambda_\phi(\tilde{s}') = \tilde{C}_\phi(\tilde{s}')^{-\tau}$. The errors in the equilibrium conditions are
\be
	\begin{array}{lcll}
	\ell_1 &=& V_\phi(\tilde{s})^{-1/\tau} \big/ \tilde{C}_\phi(\tilde{s}) - 1 & \mbox{(Euler equation)} \\[1ex]
	\ell_2 &=& \big[ {\cal Y} + (1-\delta)K - C_\phi - K'_\phi \big] \big/ {\cal Y} & \mbox{(resource constraint)} \\[1ex]
	\ell_3 &=& \min \big\{ I_\phi / {\cal Y}, \, 0 \big\} & \mbox{(irreversibility)} \\[1ex]
	\ell_4 &=& \min \big\{ C_\phi^\tau \lambda_\phi, \, 0 \big\} & \mbox{(nonnegative multiplier)} \\[1ex]
	\ell_5 &=& C_\phi^\tau \lambda_\phi \cdot I_\phi / {\cal Y} & \mbox{(complementary slackness).}
	\end{array}
	\label{eq:DSGE.errors}
\ee
The decision rules in (\ref{eq:DSGE.desiredC}) imply $\ell_2=\ldots=\ell_5=0$ for any $\phi$. Only the Euler equation remains and the loss function is 
\be
	{\cal L}(\phi) = {\cal L}_1(\phi) = \frac{1}{|{\cal B}|} \sum_{\tilde{s} \in {\cal B}} \omega(\vartheta) \, \ell_1(\tilde{s};\phi)^2.
	\label{eq:DSGE.loss}
\ee
Here $\ell_1$ measures the relative error in desired consumption, and $\omega(\vartheta)$ assigns larger weight to parameter values at which capital reverts slowly to its mean, where small Euler equation errors are compatible with sizable errors in the level of capital. In addition to the simulated states, ${\cal B}$ includes draws from a wider region of the state space; Appendix~\ref{appsec:DEQN} details the training algorithm, network architecture, and sampling scheme.

\noindent {\bf Accuracy.} A small loss does not guarantee an accurate solution: the decision rules can be inaccurate in levels, or respond too little to a parameter, even when the average Euler equation error is small \citep{ScheideggerSurbek2026}. We therefore solve the model separately at six fixed values of $\vartheta$, without pseudo states, and use these solutions solely for validation as ground-truth benchmarks. The consumption function of the surrogate deviates on average by at most 0.19\% from the ground truth at three interior points, and by at most 0.46\% at three points on the boundary of the box, where capital reverts slowly to its mean. The average Euler equation error is below 0.03\% at all six points. The means of simulated consumption and investment differ by less than 9\% of the standard deviation of the respective series. The approximation error is thus small compared to the fluctuations in the simulated data. We conclude that the surrogate is sufficiently accurate for the estimation, and we treat it as the solution of the model in the remainder of the paper. Details are provided in Appendix~\ref{appsubsec:DEQN.validation}.

\noindent {\bf Integration into SMC-ABC.} Once the network is trained, generating $Y_m \sim p(Y|\theta)$ for $m=1,\ldots,M$ in Step~1 of Algorithm~\ref{algo:smcabc.mutation} amounts to drawing a sequence of innovations, iterating on (\ref{eq:DSGE.transition}) with $\vartheta$ held fixed, and rescaling the levels by ${\cal Y}_*$. All $M$ simulations for a parameter value can be evaluated in one batch. Unlike in conventional DSGE model estimation, there is no need to re-solve the model during sampling because our surrogate encodes the decision rules for all $\theta \in \Theta$. 

\section{Numerical Illustration} 
\label{sec:numerics}

\noindent {\bf Data Generating Process.} We take the length of the period $t$ to be a quarter and simulate a single sample from the surrogate solution of the model using the parameter values
\begin{eqnarray}
	\beta &=& 0.99, \quad  \tau = 1, \quad y_* = 0.5, \quad \alpha = 0.33, \quad \delta = 0.025, \label{eq:numerics.dgp} \\
	\rho_a &=& 0.8, \quad \rho_d = 0.8,  \quad  \sigma_a = 0.01, \quad \sigma_d = 0.01. \nonumber
\end{eqnarray}
The implied steady states are $K_* = 15.5$ (capital), ${\cal Y}_* = \exp(0.5) = 1.65$ (output), and $I_*/{\cal Y}_* = 0.235$ (investment-output ratio). Starting from the steady state, $s_0 = (K_*,0,0)$, the model is simulated for periods $t=1,\ldots,T=80$ without discarding burn-in periods. 

\begin{figure}[t!]
	\caption{DSGE Model: Simulated Data}
	\label{fig:numerics.data}
	\begin{center}
		\begin{tabular}{cc}
			(a) Output and Consumption & (b) Investment-Output Ratio \\
			\includegraphics[width=0.45\textwidth, clip]{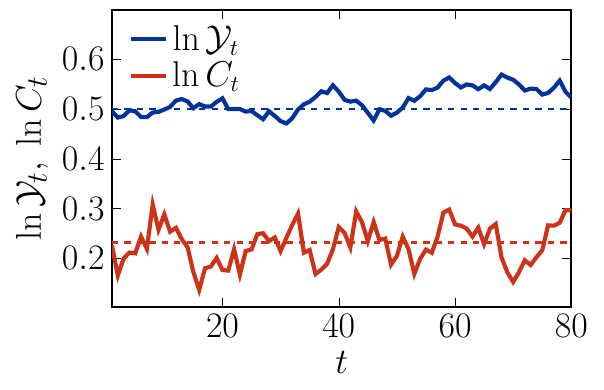} &
			\includegraphics[width=0.45\textwidth, clip]{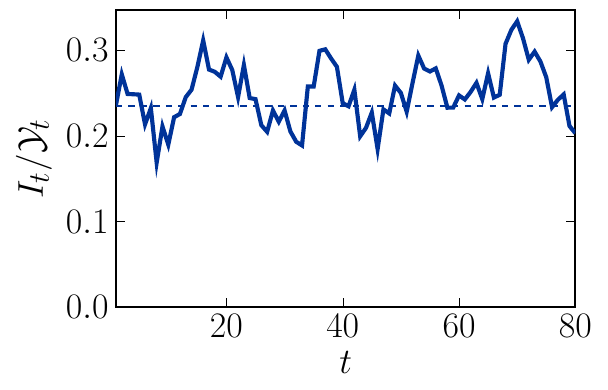}
		\end{tabular}
	\end{center}
	\vspace*{-0.5cm}
	{\footnotesize {\em Notes}: The data are simulated from the surrogate solution of the model using the parameter values in (\ref{eq:numerics.dgp}). The dashed horizontal lines indicate the steady-state values.}\setlength{\baselineskip}{4mm}
\end{figure}

We simulate the full set of model variables $(A_t,d_t,\hat{a}_t,\hat{d}_t,{\cal Y}_t,C_t,I_t,K_{t+1})$ but only use a subset of them for estimation. Specifically, our estimation sample $Y_o$ consists of log output and log consumption. In the absence of the irreversibility constraint, these variables approximately follow a linear Gaussian law of motion. We use consumption instead of investment because gross investment can be zero, leaving its logarithm undefined. Recall that ${\cal Y}_t = C_t + I_t$, and in logs
\[
\hat{y}_t \approx \frac{C_*}{{\cal Y}_*} \hat{c}_t + \left( 1- \frac{C_*}{{\cal Y}_*} \right) \hat{i}_t,
\]
where $\hat{y}_t = \ln ({\cal Y}_t/{\cal Y}_*)$, $\hat{c}_t = \ln (C_t/C_*)$, and $\hat{i}_t = \ln (I_t/I_*)$ denote log deviations from the steady state. Thus, output and consumption contain the same information as output and investment. The simulated data and the steady-state values are plotted in Figure~\ref{fig:numerics.data}. As can be seen from the right panel of the figure, the irreversibility constraint is essentially irrelevant under the maintained parameterization. The investment-output ratio fluctuates between 0.17 and 0.33 and gross investment is always positive.

\noindent {\bf Measurement Equations and Moments.} Let $x_t = [\ln {\cal Y}_t, \ln C_t]'$ and assume these variables are measured without error. In the notation of Sections~\ref{sec:primer} and~\ref{sec:smcabc}, a sample is the collection $Y = (x_1,\ldots,x_T)$. Our statistics vector $S(Y)$ consists of the mean of $x_t$ and its autocovariances of order zero and one:
\be
\bar{x} = \frac{1}{T} \sum_{t=1}^T x_t, \quad
\hat{\Gamma}_x(0) = \frac{1}{T} \sum_{t=1}^T (x_t-\bar{x})(x_t-\bar{x})', \quad
\hat{\Gamma}_x(1) = \frac{1}{T-1} \sum_{t=2}^T (x_t-\bar{x})(x_{t-1}-\bar{x})'.
\label{eq:numerics.stats}
\ee
We estimate the four parameters $\theta = (\alpha, y_*, \rho_a, \rho_d)$ and fix the remaining parameters at the values in (\ref{eq:numerics.dgp}). Because $n_s=9$, the parameters are over-identified. The mean of log output is informative about $y_*$. The mean of the log consumption-output ratio is informative about $C_*/{\cal Y}_* = 1 - I_*/{\cal Y}_*$ and thereby, conditional on $\beta$ and $\delta$, about $\alpha$; see (\ref{appeq:DSGE.ioy}) in the Appendix. The matrices $\hat{\Gamma}_x(0)$ and $\hat{\Gamma}_x(1)$ contain information about the volatility, the persistence, and the comovement of output and consumption, which depend on $\rho_a$ and $\rho_d$.

In Algorithms~\ref{algo:smcabc.main} and~\ref{algo:smcabc.mutation} each trajectory $Y_m \sim p(Y|\theta)$ is simulated in the same way as the observed sample $Y_o$: it is initialized at $s_0=(K_*,0,0)$, it has length $T=80$ and no burn-in periods are discarded. Here $K_*$ is the steady-state capital stock under the parameter values in (\ref{eq:numerics.dgp}), even if $\theta$ differs from these values. Thus, we treat the initial state as known and condition on it, which is analogous to the use of a conditional likelihood function.

\noindent {\bf Distance and Weight Matrix.} Because the elements of $S(Y)$ are correlated and measured in different units, the discrepancies between simulated and observed statistics are weighted by a positive definite $n_s \times n_s$ matrix $\Omega$. As in Section~\ref{sec:smcabc}, we use a Gaussian kernel, which in the multivariate case is given by the density of a ${\cal N}(0,h^2\Omega^{-1})$ distribution:
\begin{eqnarray}
\lefteqn{ K_h\big( S(Y) - S(Y_o) \big) } \label{eq:numerics.kernel} \\
 &=& (2\pi h^2)^{-n_s/2} |\Omega|^{1/2} \exp \left\{ - \frac{1}{2h^2} \big(S(Y)-S(Y_o)\big)' \Omega \big(S(Y)-S(Y_o)\big) \right\}. \nonumber 
\end{eqnarray}
In the notation of Section~\ref{sec:primer}, $K(\cdot)$ is then the density of a ${\cal N}(0,\Omega^{-1})$ distribution. For $n_s=1$ and $\Omega=1$ we obtain the kernel used in Section~\ref{subsec:smcabc.AR1}.\footnote{
	The term in front of the exponential function depends neither on $\theta$ nor on the simulated data. It cancels in the normalized weights of Algorithm~\ref{algo:smcabc.main} and in the acceptance probability of Algorithm~\ref{algo:smcabc.mutation}, and our implementation omits it. It would have to be included if the incremental weights were used to approximate the marginal data density.
}

The matrix $\Omega$ is meant to approximate the precision of the sample statistics stacked in $S(Y)$. If a statistic is very noisy and varies a lot across simulations, it should receive less weight than one that is fairly stable across repeated simulations. We construct $\Omega$ prior to running the SMC-ABC algorithm from an auxiliary model that can be estimated without solving the DSGE model. Specifically, we fit a VAR(2) with intercept and Gaussian innovations to the observed sample,
\be
x_t = \Phi_0 + \Phi_1 x_{t-1} + \Phi_2 x_{t-2} + u_t, \quad u_t \overset{iid}{\sim} {\cal N}(0,\Sigma_u),
\ee
simulate 5,000 samples of length $T$ from the VAR evaluated at the MLE of $(\Phi_0,\Phi_1,\Phi_2,\Sigma_u)$ and initialized at its unconditional mean, compute the statistics in (\ref{eq:numerics.stats}) for each sample, and set $\Omega$ equal to the inverse of the sample covariance matrix of these statistics.\footnote{The results are not sensitive to the details of the auxiliary model. In single runs of the algorithm with $M=100$ and $SR=0.1$ we replaced the VAR(2) by a VAR(1) and a VAR(4). Relative to the VAR(2), the posterior means changed by less than 0.01 for $\alpha$ and $y_*$, less than 0.02 for $\rho_d$, and less than 0.04 for $\rho_a$.}

\noindent {\bf Prior Distribution.} The prior distribution of $\theta = (\alpha, y_*, \rho_a, \rho_d)$ is uniform on a box $\Theta$. For $\alpha$, $\rho_a$, and $\rho_d$ the bounds are those of the domain ${\cal D}$ in Table~\ref{tab:DSGE.bounds}. For $y_*$, which is not a pseudo state of the surrogate, we use the interval $[-1.5,1.5]$. Thus, the parameters are a priori independent and $p(\theta)=0$ for $\theta \not\in \Theta$. The prior is summarized in Table~\ref{tab:numerics.prior}. It is diffuse and not centered at the parameter values of the DGP: the prior means of $\alpha$ and $y_*$ are 0.45 and 0, and the prior means of $\rho_a$ and $\rho_d$ are 0.55. Because the prior support of $\alpha$, $\rho_a$, and $\rho_d$ coincides with the bounds used in the construction of the surrogate in Section~\ref{subsec:dsge.solution}, the surrogate is never evaluated at parameter values for which it has not been trained. The parameter $y_*$ only rescales the solution.

\begin{table}[t!]
	\caption{Prior Distribution}
	\label{tab:numerics.prior}
	\begin{center}
		\begin{tabular}{lcccc} \hline \hline
			Parameter & Density & Lower Bound & Upper Bound & DGP Value \\ \hline
			$\alpha$ & Uniform & 0.20 & 0.70 & 0.33 \\
			$y_*$    & Uniform & $-1.50$ & 1.50 & 0.50 \\
			$\rho_a$ & Uniform & 0.20 & 0.90 & 0.80 \\
			$\rho_d$ & Uniform & 0.20 & 0.90 & 0.80 \\ \hline
		\end{tabular}
	\end{center}
	{\footnotesize {\em Notes:} The parameters are a priori independent. The remaining parameters are fixed at the values in (\ref{eq:numerics.dgp}): $\beta=0.99$, $\tau=1$, $\delta=0.025$, and $\sigma_a=\sigma_d=0.01$.}\setlength{\baselineskip}{4mm}
\end{table}

\noindent {\bf Results.} We run Algorithm~\ref{algo:smcabc.main} with $N=1{,}000$ particles, $\varsigma=0.95$, resampling threshold $N_T = N/2$, and $N_{MH}=1$ step of the random walk MH algorithm for the mutation. We terminate the bandwidth reduction by the stopping rule of Section~\ref{subsec:smcabc.AR1}: the algorithm stops once the average of $V_n^i$ across particles, weighted by $W_n^i$, exceeds $SR \cdot M$. We consider $M \in \{100,200\}$ simulations per particle and $SR \in \{0.1, 0.2, 0.25\}$. For each of the six configurations we run the algorithm 20 times. The runs use the same sample $Y_o$ and the same weight matrix $\Omega$ and differ only with respect to the seed of the random number generator. We first discuss the posterior distribution obtained from a single run of the algorithm and subsequently examine the variation across runs and configurations.

\begin{figure}[t!]
	\caption{DSGE Model: Marginal Posterior Distributions from a Single SMC-ABC Run}
	\label{fig:numerics.postdens}
	\begin{center}
		\begin{tabular}{cc}
		(a) $\alpha$ & (b) $y_*$ \\
		\includegraphics[width=0.45\textwidth]{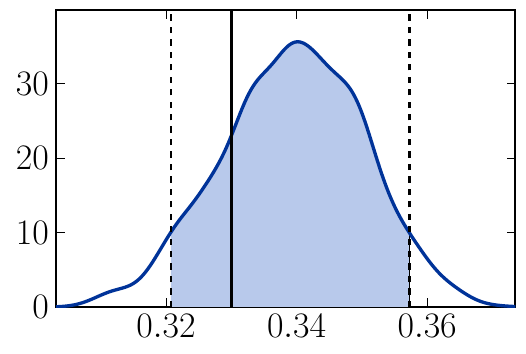} &
		\includegraphics[width=0.45\textwidth]{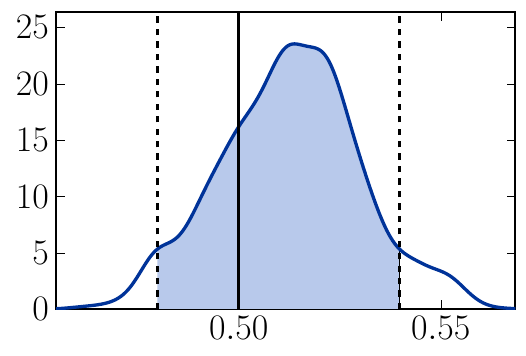} \\
		(c) $\rho_a$ & (d) $\rho_d$ \\
		\includegraphics[width=0.45\textwidth]{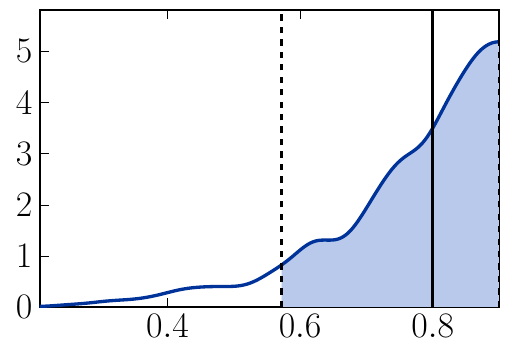} &
		\includegraphics[width=0.45\textwidth]{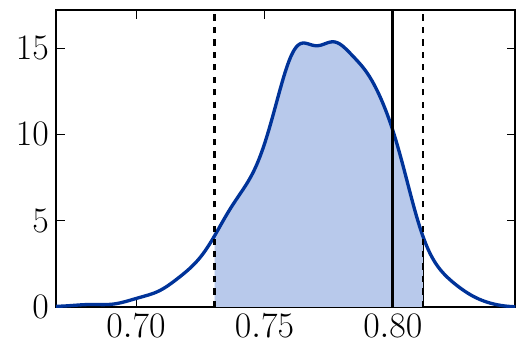} \\
		\end{tabular}
	\end{center}
	{\footnotesize {\em Notes}: Kernel density estimates based on the particles $\{\theta_{N_h}^i,W_{N_h}^i\}_{i=1}^N$ from the terminal stage of a single run of Algorithm~\ref{algo:smcabc.main} with $M=100$ and $SR=0.2$. The solid vertical lines indicate the parameter values of the DGP. The dashed vertical lines are the boundaries of the 90\% highest posterior density (HPD) sets, which are shaded. In Panel (c) the upper boundary of the HPD set coincides with the upper bound of the prior support, which is 0.9. The horizontal axes do not cover the full support of the prior. Configuration: $T=80$, Gaussian kernel, $N=1{,}000$, $\varsigma=0.95$, $N_{MH}=1$.}\setlength{\baselineskip}{4mm}
\end{figure}

Figure~\ref{fig:numerics.postdens} depicts the marginal posterior distributions of the four parameters for a run with $M=100$ and $SR=0.2$. The posterior distributions of $\alpha$, $y_*$, and $\rho_d$ are approximately bell-shaped and much more concentrated than the prior. The posterior standard deviations are 0.01, 0.02, and 0.03, compared with prior standard deviations of 0.14, 0.87, and 0.20, respectively. The 90\% HPD sets, $[0.32,0.36]$, $[0.48,0.54]$, and $[0.73,0.81]$, cover the parameter values of the DGP. The posterior of the productivity shock autocorrelation $\rho_a$ looks different. The density is increasing in $\rho_a$ and attains its maximum at the upper bound of the prior support. The 90\% HPD set is $[0.57,0.90]$ and covers almost half of the prior support. It contains the DGP value, and the posterior mean is 0.75. The nine statistics in $S(Y_o)$ provide less information about $\rho_a$ than about the other three parameters. 

\begin{figure}[t!]
	\caption{DSGE Model: Posterior Means Across Repeated SMC-ABC Runs}
	\label{fig:numerics.postmeans}
	\begin{center}
		\begin{tabular}{cc}
		(a) $\hat\mean_{ABC}[\alpha|S(Y_o)]$ &
		(b) $\hat\mean_{ABC}[y_*|S(Y_o)]$ \\
		\includegraphics[width=0.45\textwidth, clip]{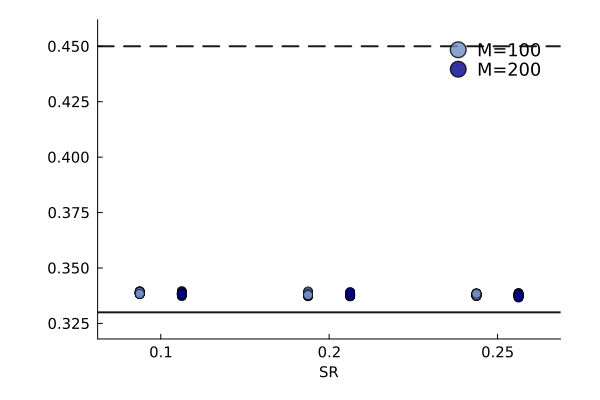} &
		\includegraphics[width=0.45\textwidth, clip]{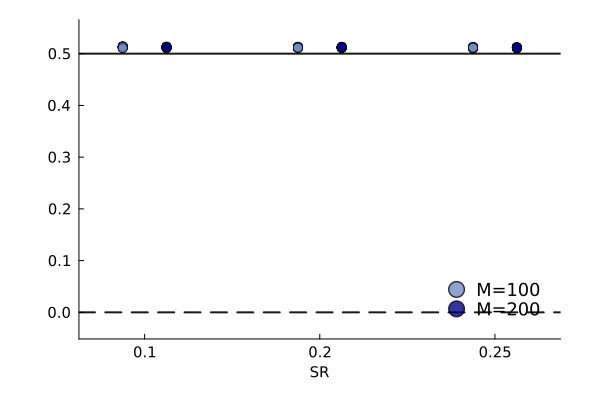} \\
		(c) $\hat\mean_{ABC}[\rho_a|S(Y_o)]$ &
		(d) $\hat\mean_{ABC}[\rho_d|S(Y_o)]$ \\
		\includegraphics[width=0.45\textwidth, clip]{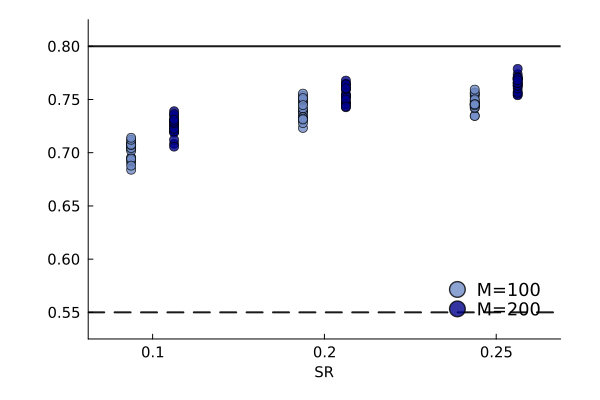} &
		\includegraphics[width=0.45\textwidth, clip]{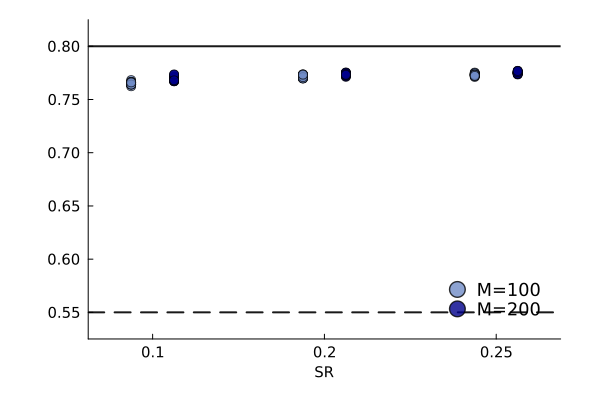} \\
		\end{tabular}
	\end{center}
	{\footnotesize {\em Notes}: $\hat\mean_{ABC}[\cdot|S(Y_o)]$ is the Monte Carlo approximation of the expected value under the ABC posterior. Each dot is the posterior mean estimate from one run of Algorithm~\ref{algo:smcabc.main}. There are 20 runs for each combination of $SR \in \{0.1,0.2,0.25\}$ and $M \in \{100, 200\}$. The algorithm terminates when the weighted average of $V_n^i$ exceeds $SR \cdot M$. Configuration: $T=80$, Gaussian kernel, $N=1{,}000$, $\varsigma=0.95$, $N_{MH}=1$. The solid horizontal lines indicate the parameter values of the DGP and the dashed lines the prior means.}\setlength{\baselineskip}{4mm}
\end{figure}

\begin{table}[t!]
	\caption{DSGE Model: Summary of SMC-ABC Runs}
	\label{tab:numerics.results}
	\begin{center}
		{\footnotesize \setlength{\tabcolsep}{4pt}
		\begin{tabular}{cc@{\hspace{12pt}}ccc@{\hspace{12pt}}cc@{\hspace{10pt}}cc@{\hspace{10pt}}cc@{\hspace{10pt}}cc} \hline \hline
			& & & & & \multicolumn{2}{c}{$\alpha$} & \multicolumn{2}{c}{$y_*$} & \multicolumn{2}{c}{$\rho_a$} & \multicolumn{2}{c}{$\rho_d$} \\
			$M$ & $SR$ & $N_h$ & $h_{N_h}$ & Time & Mean & StdD & Mean & StdD & Mean & StdD & Mean & StdD \\ \hline
			100 & 0.10 & 80 & 1.18 & 24 & 0.339 & 0.0004 & 0.513 & 0.0010 & 0.702 & 0.0086 & 0.765 & 0.0013 \\
			100 & 0.20 & 86 & 0.97 & 25 & 0.338 & 0.0006 & 0.512 & 0.0006 & 0.740 & 0.0093 & 0.772 & 0.0013 \\
			100 & 0.25 & 87 & 0.93 & 26 & 0.338 & 0.0004 & 0.512 & 0.0008 & 0.747 & 0.0065 & 0.773 & 0.0010 \\
			200 & 0.10 & 84 & 1.04 & 34 & 0.338 & 0.0006 & 0.512 & 0.0008 & 0.725 & 0.0089 & 0.769 & 0.0019 \\
			200 & 0.20 & 87 & 0.90 & 35 & 0.338 & 0.0006 & 0.512 & 0.0008 & 0.755 & 0.0078 & 0.774 & 0.0011 \\
			200 & 0.25 & 89 & 0.85 & 34 & 0.338 & 0.0006 & 0.512 & 0.0006 & 0.765 & 0.0065 & 0.775 & 0.0009 \\ \hline
			\multicolumn{5}{l}{DGP value}   & 0.330 & & 0.500 & & 0.800 & & 0.800 & \\
			\multicolumn{5}{l}{Prior mean}  & 0.450 & & 0.000 & & 0.550 & & 0.550 & \\ \hline
		\end{tabular}}
	\end{center}
	{\footnotesize {\em Notes}: $N_h$ is the number of stages, $h_{N_h}$ is the terminal bandwidth, and Time is the run time in minutes; each is averaged across the 20 runs. Mean and StdD are the mean and the standard deviation of the posterior mean estimates across the 20 runs. Configuration: see Figure~\ref{fig:numerics.postmeans}.}\setlength{\baselineskip}{4mm}
\end{table}

The posterior mean estimates of the four parameters across the 20 runs are plotted in Figure~\ref{fig:numerics.postmeans} and summarized in Table~\ref{tab:numerics.results}. Two findings stand out. 
First, the SMC-ABC approximations are stable. The standard deviation of the posterior mean estimates across runs is at most 0.001 for $\alpha$ and $y_*$, less than 0.002 for $\rho_d$, and less than 0.01 for $\rho_a$. For each parameter this is less than one tenth of the posterior standard deviation.
Second, the tuning parameters $SR$ and $M$ affect the estimates through the terminal bandwidths, which are also reported in Table~\ref{tab:numerics.results}. Raising $SR$ from 0.1 to 0.25 adds between five and seven stages and lowers the terminal bandwidth by approximately 20\%. 
For a given $SR$ the terminal bandwidth is about 10\% lower for $M=200$ than for $M=100$. To provide some interpretation of the bandwidth scale, recall that the kernel in (\ref{eq:numerics.kernel}) is the density of a ${\cal N}(0,h^2\Omega^{-1})$ distribution and that $\Omega^{-1}$ approximates the covariance matrix of the sampling distribution of $S(Y)$. Thus, terminal bandwidths between 0.85 and 1.18 imply that the noise that the kernel adds to the statistics is of the same order of magnitude as their sampling variation. As we saw in the analytical calculations for the location model in Section~\ref{sec:primer}, in practice the ABC posterior is more diffuse than the posterior that would be obtained in the $h \longrightarrow 0$ limit. For the well-identified parameters this is inconsequential: the posterior means of $\alpha$, $y_*$, and $\rho_d$ change by at most 0.01 across configurations. For $\rho_a$ the bandwidth matters. As the terminal bandwidth falls from 1.18 to 0.85, the posterior mean of $\rho_a$ rises from 0.70 to 0.77, away from the prior mean and toward the DGP value, and the posterior standard deviation falls from 0.16 to 0.12.

A run takes on average 24 to 26 minutes for $M=100$ and 34 to 35 minutes for $M=200$, using 12 parallel workers. It comprises 80 to 89 stages, each of which requires the simulation of $N \cdot M$ trajectories from the surrogate. Doubling the number of simulations raises the run time by only about 40\% because all $M$ trajectories for a parameter value are simulated in one batch.

\section{Conclusion}
\label{sec:conclusion}

We combined an SMC implementation of ABC with a neural network surrogate for the model solution to estimate a nonlinear DSGE model without a filter and without re-solving the model during the estimation. ABC requires a bandwidth choice that scales the discrepancies between observed and simulated sample statistics. Starting from a large bandwidth, the SMC algorithm adaptively reduces the bandwidth until the dispersion of the kernel evaluations indicates that the Monte Carlo approximation of the ABC likelihood is about to become unstable. In our application to a model with irreversible investment, the resulting posterior approximations are stable across repeated runs, and a run takes approximately half an hour. The convenience of likelihood-free ABC is associated with two types of information loss. First, the ABC posterior conditions on a set of sample statistics, which may contain less information than the full-sample likelihood function. Second, because the bandwidth cannot be driven to zero in practice, the ABC posterior is more diffuse than the posterior that would be obtained by conditioning on these statistics exactly. In our application this is inconsequential for the parameters that are well identified by the statistics, but it matters for a weakly identified parameter. The choice of statistics is therefore important, and statistics that are tailored to the nonlinearities of the model may sharpen the inference.

\bibliography{ABC_ref}


\newpage

\renewcommand{\thepage}{A.\arabic{page}}
\setcounter{page}{1}

\begin{appendix}
\markright{This Version: \today }
\renewcommand{\theequation}{A.\arabic{equation}}
\setcounter{equation}{0}

\renewcommand*\thetable{A-\arabic{table}}
\setcounter{table}{0}
\renewcommand*\thefigure{A-\arabic{figure}}
\setcounter{figure}{0}

\addtocontents{toc}{\protect\setcounter{tocdepth}{1}}

\begin{center}

	{\fontsize{19}{25}\selectfont {\bf Appendix}}\\[5pt]

	{\fontsize{15}{20}\selectfont {\bf Sequential ABCs to Estimate Nonlinear DSGEs}}\\[20pt]

	\begin{normalsize}
		\begin{minipage}{0.3\textwidth}
			\centering
			Marko Mlikota \\ \emph{\small Geneva Graduate Institute \\ \colW{.}}
		\end{minipage}
		\begin{minipage}{0.3\textwidth}
			\centering
			Simon Scheidegger \\ \emph{\small University of Lausanne, \\ Grantham Institute, LSE}
		\end{minipage}
		\begin{minipage}{0.3\textwidth}
			\centering
			Frank Schorfheide \\ \emph{\small University of Pennsylvania, \\ CEPR, PIER, NBER}
		\end{minipage}
	\end{normalsize}
\end{center}

\noindent This Appendix consists of the following sections:

\begin{itemize}
	\item[A.] Derivations for the Irreversible Investment Model
	\item[B.] Deep Equilibrium Net Solution and Validation
\end{itemize}


%

\section{Derivations for the Irreversible Investment Model}
\label{appsec:DSGE}

This section provides derivations for the model in Section~\ref{subsec:dsge.model}. Section~\ref{appsubsec:DSGE.SS} derives the steady state and expresses $A_*$ as a function of steady-state output ${\cal Y}_*$. Section~\ref{appsubsec:DSGE.loglin} presents the log-linear approximation of the model under the assumption that the irreversibility constraint does not bind.

\subsection{Steady State}
\label{appsubsec:DSGE.SS}

In the steady state $K=K'=K_*$, $A=A'=A_*$, and $d=d'=d_*=1$. In turn, $C(\cdot)=C_*$, and $\lambda(\cdot)=\lambda_*$. The equilibrium conditions become
\begin{eqnarray}
	0&=& -C_*^{-\tau} + \lambda_* + \beta C_*^{-\tau}[ \alpha A_*K_*^{\alpha-1} + 1-\delta] - \beta \lambda_*(1-\delta), \\
	0&=& \lambda_*(K_* - (1-\delta)K_*), \\
	K_*&=& A_* K_*^\alpha +(1-\delta) K_* -C_*. 
\end{eqnarray} 
We guess and verify that in the steady state the irreversibility constraint is not binding and $\lambda_*=0$. Then the equilibrium conditions simplify to 
\begin{eqnarray}
	1&=&  \beta [ \alpha A_*K_*^{\alpha-1} + 1-\delta], \\
	K_*&=& A_* K_*^\alpha +(1-\delta) K_* -C_*, \\
	I_*&=&  \delta K_*, \\
	{\cal Y}_*&=& A_* K_*^\alpha.
\end{eqnarray} 
Thus, we can solve for the aggregate capital stock:
\be
K_* = \left[\frac{1}{\alpha A_*} \left(\frac{1}{\beta} - 1+\delta\right) \right]^{1/(\alpha-1)}
\ee
and various ratios
\be
\frac{I_*}{K_*} = \delta, \quad \frac{{\cal Y}_*}{K_*} = A_* K_*^{\alpha-1}, \quad \frac{C_*}{K_*} = A_* K_*^{\alpha-1} - \delta, \quad \frac{C_*}{{\cal Y}_*} = 1 - \frac{\delta}{A_*}K_*^{1-\alpha}, \quad
\frac{I_*}{{\cal Y}_*} = \frac{\delta}{A_*}K_*^{1-\alpha}.
\ee  

Note that $A_*$ is a parameter that determines the level of capital and output in the economy. For prior elicitation and estimation, it is convenient to reparameterize the model in terms of ${\cal Y}_*$ and treat $A_*$ as an endogenous object. Using
\be
{\cal Y}_* = A_* K_*^\alpha = A_*^{1/(1-\alpha)} \left[\frac{1}{\alpha} \left(\frac{1}{\beta} - 1+\delta\right) \right]^{\alpha/(\alpha-1)}
\ee  
we obtain that
\be
A_* = {\cal Y}_*^{1-\alpha} \left[\frac{1}{\alpha} \left(\frac{1}{\beta} - 1+\delta\right) \right]^{\alpha}.
\ee
Moreover, the investment-output ratio is given by
\be
\frac{I_*}{{\cal Y}_*} = \alpha \delta \left(\frac{1}{\beta} - 1+\delta\right)^{-1}.
\label{appeq:DSGE.ioy}
\ee
Thus, the long-run averages of output and investment identify ${\cal Y}_*$ and provide a restriction on $(\alpha,\beta,\delta)$.

\subsection{Log-Linearization Ignoring the Constraint}
\label{appsubsec:DSGE.loglin}

Ignoring the irreversibility constraint we can write the equilibrium conditions as 
\begin{eqnarray}
	C_t^{-\tau} &=& \beta \mathbb{E}_t \bigg\{ d_{t+1} C_{t+1}^{-\tau} [\alpha A_{t+1}K_{t+1}^{\alpha-1} + 1 - \delta] \bigg\}, \\
	K_{t+1} &=& A_{t}K_t^\alpha + (1-\delta) K_t - C_t.
\end{eqnarray}
Let $\hat{c}_t = \ln (C_t/C_*)$ and $\hat{k}_t = \ln (K_t/K_*)$ denote log deviations from the steady state. Log-linearization yields
\begin{eqnarray}
	-\tau \hat{c}_t &=& \mathbb{E}_t[\hat{d}_{t+1}] - \tau \mathbb{E}_{t}[\hat{c}_{t+1}] + \left(1 -\beta(1-\delta) \right)\left( \mathbb{E}_t[\hat{a}_{t+1}] + (\alpha-1)\hat{k}_{t+1} \right) \\
	\hat{k}_{t+1} &=& A_* K_*^{\alpha-1} [\hat{a}_t + \alpha \hat{k}_t] + (1-\delta) \hat{k}_t - \frac{C_*}{K_*} \hat{c}_t \\
	\hat{a}_t &=& \rho_a \hat{a}_{t-1} + \sigma_a \epsilon_{a,t} \\
	\hat{d}_t &=& \rho_d \hat{d}_{t-1} + \sigma_d \epsilon_{d,t}.
\end{eqnarray}

\section{Deep Equilibrium Net Solution and Validation}
\label{appsec:DEQN}

This section explains how we compute the surrogate that is used in Section~\ref{subsec:dsge.solution}. Section~\ref{appsubsec:DEQN.setting} states the approximation problem and defines the neural network and the loss function. Section~\ref{appsubsec:DEQN.algo} presents the training algorithm that minimizes this loss. Section~\ref{appsubsec:DEQN.application} applies the algorithm to the irreversible investment model. Section~\ref{appsubsec:DEQN.validation} compares the surrogate to solutions that are computed separately at fixed parameter values.

\subsection{General Setting}
\label{appsubsec:DEQN.setting}

\noindent {\bf Objective.} At every stage, the SMC-ABC algorithm simulates the model at new parameter values. We therefore need the decision rules as a function of the state {\em and} the parameters. We approximate them by
\be
	{\cal P}(s,\vartheta) \; \approx \; {\cal P}_\phi(s,\vartheta) = {\cal H}\big(\tilde{s}, {\cal N}_\phi(\tilde{s})\big), \quad
	\tilde{s} = (s,\vartheta) \in \reals^{d_s+d_\vartheta},
	\label{appeq:DEQN.objective}
\ee
for all states $s \in \reals^{d_s}$ that are relevant for the simulation and all $\vartheta \in {\cal D} = [\underline{\vartheta},\overline{\vartheta}] \subset \reals^{d_\vartheta}$. In our application, $s=(K,\hat{a},\hat{d})$ contains one endogenous and two exogenous states, $d_s=3$, and $\vartheta = (\alpha,\delta,\tau,\rho_a,\rho_d)$ contains $d_\vartheta=5$ parameters. The network has $d_s+d_\vartheta=8$ inputs and a single output, from which the output map ${\cal H}$ computes the four decision rules in (\ref{eq:DSGE.desiredC}). The equilibrium conditions, the approximation, and the loss function are given in (\ref{eq:DEQN.equilibrium}) to (\ref{eq:DEQN.loss}), with $s$ replaced by $\tilde{s}$ and $\vartheta'=\vartheta$ added to the law of motion. This extension does not alter the economics of the model: the equilibrium conditions at $(s,\vartheta)$ only involve decision rules at the same $\vartheta$.

\noindent {\bf Dimensionality.} Classical global methods solve the equilibrium conditions on a grid. With ten points per dimension, the grid has $10^3$ points if the parameters are fixed and $10^8$ points if they are treated as states. By contrast, a neural network does not require a grid: because decision rules vary smoothly across nearby parameter values, a single network learns them jointly.

\noindent {\bf Training without Pre-Computed Solutions.} A supervised surrogate, as in \cite{ChenDidisheimScheidegger2026}, is fitted to pre-computed input-output pairs of the original model. Here this would require solving the model at many parameter values, which is the cost that we want to avoid. A DEQN is self-supervised: the errors in the equilibrium conditions can be evaluated for any candidate ${\cal P}_\phi$, and the training minimizes them directly.

\noindent {\bf Neural Network.} A feedforward neural network with $L$ hidden layers is a composition of affine transformations and nonlinear activation functions,
\be
	{\cal N}_\phi = {\cal T}_{L+1} \circ \sigma_L \circ {\cal T}_L \circ \cdots \circ \sigma_1 \circ {\cal T}_1, \quad {\cal T}_l(z) = W_l z + b_l,
	\label{appeq:DEQN.architecture}
\ee
where $\sigma_l$ is an activation function, such as $\tanh$, that is applied elementwise and the vector $\phi \in \reals^{n_\phi}$ collects all weight matrices $W_l$ and bias vectors $b_l$. The output map ${\cal H}$ has no trainable weights and enforces economic feasibility restrictions on every candidate ${\cal P}_\phi$.

\noindent {\bf Loss Function.} We replace the conditional expectation in (\ref{eq:DEQN.equilibrium}) by a quadrature rule with nodes $\epsilon_q$ and weights $\varpi_q$, $q=1,\ldots,Q$. The loss function is
\begin{eqnarray}
	{\cal L}(\phi) &=& \sum_i \frac{1}{|{\cal B}|} \sum_{\tilde{s} \in {\cal B}} \omega_i(\tilde{s}) \, \ell_i(\tilde{s};\phi)^2, \label{appeq:DEQN.loss} \\
	\ell_i(\tilde{s};\phi) &=& {\cal E}_i \bigg( \tilde{s}, \, {\cal P}_\phi(\tilde{s}), \, \sum_{q=1}^Q \varpi_q \, {\cal G}_i \big(\tilde{s},\tilde{s}'_q,{\cal P}_\phi(\tilde{s}),{\cal P}_\phi(\tilde{s}'_q) \big) \bigg), \nonumber
\end{eqnarray}
where $\tilde{s}'_q = {\cal F}\big(\tilde{s},{\cal P}_\phi(\tilde{s}),\epsilon_q \big)$. Here ${\cal G}_i$ is the term inside the conditional expectation of equilibrium condition $i$, and ${\cal E}_i$ converts the approximated expectation into a unit-free error. For the Euler equation error $\ell_1$ in (\ref{eq:DSGE.errors}), the sum over $q$ approximates $V_\phi(\tilde{s})$ and ${\cal E}_1$ is nonlinear in $V_\phi(\tilde{s})$. Each $\tilde{s}$ and its successors $\tilde{s}_q'$ share the same $\vartheta$. The expectation is computed across the quadrature nodes before squaring the error, since squaring node by node would add the conditional variance to the loss and bias its minimizer. Equilibrium conditions that hold by construction do not contribute to the loss.

\subsection{Training Algorithm}
\label{appsubsec:DEQN.algo}

\noindent {\bf Updating the Weights.} The training moves the weights against the gradient of the loss, $\phi \leftarrow \phi - \eta \nabla_\phi {\cal L}(\phi)$, where $\eta$ is the learning rate. We use the Adam optimizer, which adapts the step size for each weight \citep{KingmaBa2015}. The network enters the loss through the decision rules in the current and in the next period, and the gradient accounts for both, including the dependence of next-period capital $K'_\phi$ on $\phi$. Once Adam stalls, we refine the solution with Levenberg-Marquardt steps \citep{Levenberg1944,Marquardt1963}, which exploit the sum-of-squares structure of the loss. Let $r(\phi)$ be the stacked vector of weighted errors $\sqrt{\omega_i(\tilde{s})} \, \ell_i(\tilde{s};\phi)$, such that ${\cal L}(\phi) = r(\phi)'r(\phi)/|{\cal B}|$, and $J=\partial r/\partial \phi'$ its Jacobian. A step is given by
\be
	\Delta \phi = - \left( J'J + \kappa \, \frac{\mbox{tr}(J'J)}{|{\cal B}|} \, {\cal I} \right)^{-1} J' r(\phi),
	\label{appeq:DEQN.lm}
\ee
where ${\cal I}$ is the identity matrix. If a step lowers the loss, it is accepted and the damping parameter $\kappa$ is reduced; otherwise, the step is rejected and $\kappa$ is increased.

\noindent {\bf Choosing the Parameters and the States.} We cover the box $[\underline{\vartheta},\overline{\vartheta}]$ with its vertices and with random draws, some of which are replaced as the training proceeds. For each parameter vector we simulate the model under the current decision rules, holding $\vartheta$ fixed along the path. The training states are thus concentrated in the region of the state space visited under $\vartheta$. Because they depend on the decision rules, the simulation is repeated regularly. We call one simulation and the updates that use its states a round. A round consists of 16 Adam updates in the first training stage and at most 6 Levenberg-Marquardt steps in the second. At the start of each round, one-quarter of the uniform draws are replaced, and all paths are continued under the updated decision rules. Algorithm~\ref{algo:DEQN.training} combines these elements.

\begin{algorithm}[t!]
\setcounter{algorithm}{\value{algo}}
\caption{Deep Equilibrium Net with Parameters as Pseudo States}
\label{algo:DEQN.training}
\small \setstretch{1.15}
\begin{algorithmic}[1]
	\Require equilibrium conditions ${\cal R}$, law of motion ${\cal F}$, network ${\cal N}_\phi$ and output map ${\cal H}$, quadrature rule $\{\epsilon_q,\varpi_q\}_{q=1}^Q$, parameter box $[\underline{\vartheta},\overline{\vartheta}]$
	\State initialize the weights $\phi$
	\State choose parameter vectors $\vartheta^j$: the vertices of the box and uniform draws from it
	\State start simulated paths for each $\vartheta^j$
	\Repeat \Comment{stage 1: initial guess}
		\State replace a fraction of the uniform draws $\vartheta^j$ and start new paths for them \label{line:DEQN.draw}
		\State simulate all paths forward under ${\cal P}_\phi(s,\vartheta^j)$, holding $\vartheta^j$ fixed along each path
		\State collect the visited states $\tilde{s}=(s,\vartheta^j)$ and add off-path states from a wider region \label{line:DEQN.collect}
		\For{each mini-batch ${\cal B}$ of the collected states}
			\State evaluate ${\cal L}(\phi)$ in (\ref{appeq:DEQN.loss}) and take an Adam step along $-\nabla_\phi {\cal L}(\phi)$
		\EndFor
	\Until{the loss falls below a threshold (Table~\ref{apptab:DEQN.settings})}
	\Repeat \Comment{stage 2: refinement}
		\State update the parameter vectors and simulate as in lines \ref{line:DEQN.draw} to \ref{line:DEQN.collect} to obtain ${\cal B}$
		\State linearize the stacked errors $r(\phi)$ on ${\cal B}$ and take Levenberg-Marquardt steps (\ref{appeq:DEQN.lm})
	\Until{a fixed number of rounds is reached (Table~\ref{apptab:DEQN.settings})}
	\State validate the solution against separate solutions at fixed $\vartheta$
	\State \Return surrogate ${\cal P}_\phi(s,\vartheta)$ for all $\vartheta \in [\underline{\vartheta},\overline{\vartheta}]$
\end{algorithmic}
\end{algorithm}

\subsection{Application to the Irreversible Investment Model}
\label{appsubsec:DEQN.application}

\noindent {\bf Components.} The state is $\tilde{s}=(K,\hat{a},\hat{d},\vartheta)$. The law of motion, the decision rules, and the errors are given in (\ref{eq:DSGE.transition}), (\ref{eq:DSGE.desiredC}), and (\ref{eq:DSGE.errors}). Only the Euler equation contributes to the loss, which takes the form (\ref{eq:DSGE.loss}). The weight $\omega(\vartheta)$ is proportional to $1/(1-\xi(\vartheta))$, where $\xi(\vartheta)$ is the stable root of the linearized deterministic model. 

\noindent {\bf Network Architecture.} We standardize the inputs of the network. Capital is measured in log deviations from its deterministic steady state $K_*(\vartheta)$ (Appendix~\ref{appsubsec:DSGE.SS}), $\hat{a}$ and $\hat{d}$ are divided by their unconditional standard deviations, and $\vartheta$ is mapped affinely to $[-1,1]^{d_\vartheta}$. The network ${\cal N}_\phi$ in (\ref{appeq:DEQN.architecture}) uses two hidden layers of 32 $\tanh$ units to parameterize the log of desired consumption relative to its steady state via an output layer that is monotone in capital.\footnote{The shocks and the parameters pass through the two hidden layers, which determine the coefficients of an output layer with 32 $\tanh$ units in capital. Capital itself enters only in this output layer. The signs of these coefficients are restricted so that consumption increases in capital, and the weights are initialized so that desired consumption is proportional to output without relying on a pre-computed model solution.} In total, the network has 4,513 weights.

\noindent {\bf Sampling and Training.} Table~\ref{apptab:DEQN.settings} lists the settings for Algorithm~\ref{algo:DEQN.training}. Of the 512 parameter vectors, 32 are the vertices of ${\cal D} = [\underline{\vartheta},\overline{\vartheta}]$, included because approximation accuracy tends to be lowest near the edges of the domain, and 480 are independent uniform draws on ${\cal D}$; each vertex is assigned 16 simulated paths and each uniform draw 3 paths. The path for a new parameter vector starts at the capital stock at which capital settles in the absence of shocks under the current decision rules. Because one-quarter of the uniform draws are replaced in every round, with 570 rounds in stage 1 and 73 rounds in stage 2, the training uses more than 77,000 different parameter vectors. No draw is discarded: condition (\ref{eq:DSGE.wellposed}) holds on all of ${\cal D}$, which our implementation verifies prior to training. The states from the wider region discipline the decision rules at states that are rarely visited.\footnote{These states are drawn uniformly from a box that is somewhat larger than the region that capital and the shocks can reach under the current decision rules and the quadrature rule.} The training simulations truncate the shocks (Table~\ref{apptab:DEQN.settings}), whereas the simulations for the estimation and for the validation in Section~\ref{appsubsec:DEQN.validation} do not. The surrogate is therefore occasionally evaluated at shock values outside its training range: in about 8\% of the periods if the autocorrelation of a shock is at its lower bound of 0.2, and practically never at 0.8, the DGP value. Points 2, 3, and 6 in Table~\ref{apptab:DEQN.accuracy}, at which $\rho_a$ is between 0.20 and 0.46, give no indication that the accuracy deteriorates there. No such check is available for $\hat{d}$ because $\rho_d=0.8$ at all six points. Finally, the stage 2 refinement is important because Adam stalls at errors that are small but still compatible with sizable errors in the level of capital.

\begin{table}[t!]
	\caption{Settings for the Training of the Surrogate}
	\label{apptab:DEQN.settings}
	\begin{center}
		\begin{tabular}{ll} \hline \hline
			Parameter vectors & 512: 32 vertices and 480 uniform draws \\
			New draws & one quarter of the uniform draws in every round \\
			Simulated paths & 1,952 paths, 16 periods per round \\
			Training states & 2/3 from simulated paths, 1/3 from a wider region \\ 
			Stage 1: Adam & 9,120 updates, learning rate $10^{-4}$, threshold $10^{-5}$ \\
			 & 16,384 states per round, in 16 mini-batches of 1,024 \\
			Stage 2: Levenberg-Marquardt & 73 rounds, 40,000 states and at most 6 steps per round \\ \hline
		\end{tabular}
	\end{center}
	{\footnotesize {\em Notes}: The vertices receive approximately one quarter of the simulated paths. In every round, the states from simulated paths are a random subset of the $1{,}952 \times 16 = 31{,}232$ simulated states. For each new $\vartheta$ the first 200 periods are discarded. In the training simulations $\hat{a}$ and $\hat{d}$ are truncated at the largest values that can be reached under the quadrature rule.}\setlength{\baselineskip}{4mm}
\end{table}

\subsection{Validation}
\label{appsubsec:DEQN.validation}

\noindent {\bf Design.} We solve the model separately at six values of $\vartheta$, using a DEQN with state $s=(K,\hat{a},\hat{d})$, and treat these solutions as the ground truth. Points 1 to 3 are Latin hypercube draws of $(\alpha,\delta,\tau,\rho_a)$ from the box. At Points 4 to 6 these parameters are at their bounds, with $\delta=0.01$, where the solution is most difficult to approximate. We set $\rho_d=0.8$, such that Points 4 to 6 lie on the boundary of the box but are not vertices. Because these benchmark solutions are also numerical (trained with the same two-stage method to an average Euler equation error of at most 0.0071\%), errors common to both approximations would not be visible in the comparison.

\begin{table}[t!]
	\caption{Accuracy of the Surrogate}
	\label{apptab:DEQN.accuracy}
	\begin{center}
		{\footnotesize \setlength{\tabcolsep}{4pt}
		\begin{tabular}{crrrrr@{\hspace{12pt}}rrr@{\hspace{12pt}}cc@{\hspace{12pt}}c} \hline \hline
			& \multicolumn{5}{c}{Parameters} & \multicolumn{3}{c}{Capital $\bar{K}$} & \multicolumn{2}{c}{Consumption Diff.} & Euler Eq. \\
			Point & $\alpha$ & $\delta$ & $\tau$ & $\rho_a$ & $\rho_d$ & Truth & Surrogate & Diff.\ [\%] & Mean [\%] & Max [\%] & Error [\%] \\ \hline
			1 & 0.504 & 0.0808 & 3.52 & 0.814 & 0.8 & 5.662 & 5.664 & 0.03 & 0.007 & 0.021 & 0.0007 \\
			2 & 0.641 & 0.0463 & 0.998 & 0.392 & 0.8 & 11.972 & 11.933 & 0.33 & 0.194 & 0.219 & 0.0066 \\
			3 & 0.258 & 0.0311 & 1.97 & 0.452 & 0.8 & 6.465 & 6.462 & 0.04 & 0.012 & 0.036 & 0.0006 \\ \hline
			4 & 0.2 & 0.01 & 0.9 & 0.9 & 0.8 & 10.606 & 10.575 & 0.29 & 0.138 & 0.678 & 0.0246 \\
			5 & 0.7 & 0.01 & 0.9 & 0.9 & 0.8 & 42.334 & 41.846 & 1.15 & 0.457 & 0.890 & 0.0175 \\
			6 & 0.2 & 0.01 & 4 & 0.2 & 0.8 & 10.656 & 10.551 & 0.98 & 0.158 & 0.196 & 0.0046 \\ \hline
		\end{tabular}}
	\end{center}
	{\footnotesize {\em Notes}: $\beta=0.99$, $\sigma_a=\sigma_d=0.01$, $y_*=0$. $\bar{K}$ is the level at which capital settles if all innovations are zero. It differs from $K_*$ because the decision rules account for risk. All differences are absolute values of relative differences, $100 \cdot |\mbox{Surrogate}/\mbox{Truth} - 1|$. Consumption Diff.: mean and maximum over 10,000 states simulated from the truth. Euler Eq.\ Error: mean absolute Euler equation error in units of consumption along a path of 10,000 periods simulated from the surrogate. It coincides with $|\ell_1|$ if the constraint is slack.}\setlength{\baselineskip}{4mm}
\end{table}

\begin{table}[t!]
	\caption{Simulated Moments}
	\label{apptab:DEQN.moments}
	\begin{center}
		{\footnotesize
		\begin{tabular}{clcccccc} \hline \hline
			& & \multicolumn{2}{c}{$K$} & \multicolumn{2}{c}{$C$} & \multicolumn{2}{c}{$I$} \\
			Point & Solution & Mean & StdD & Mean & StdD & Mean & StdD \\ \hline
			1 & Truth     & 5.6521 & 0.1979 & 0.5530 & 0.0113 & 0.4567 & 0.0225 \\
			  & Surrogate & 5.6535 & 0.1976 & 0.5530 & 0.0113 & 0.4568 & 0.0225 \\
			2 & Truth     & 11.9632 & 0.3674 & 0.4798 & 0.0270 & 0.5537 & 0.0327 \\
			  & Surrogate & 11.9241 & 0.3668 & 0.4794 & 0.0270 & 0.5519 & 0.0326 \\
			3 & Truth     & 6.4849 & 0.2239 & 0.8075 & 0.0211 & 0.2014 & 0.0241 \\
			  & Surrogate & 6.4824 & 0.2238 & 0.8074 & 0.0211 & 0.2013 & 0.0240 \\ \hline
			4 & Truth     & 10.6086 & 0.6003 & 0.9061 & 0.0524 & 0.1061 & 0.0525 \\
			  & Surrogate & 10.5761 & 0.5917 & 0.9058 & 0.0514 & 0.1058 & 0.0516 \\
			5 & Truth     & 41.7842 & 1.4391 & 0.7167 & 0.0526 & 0.4181 & 0.0559 \\
			  & Surrogate & 41.3197 & 1.4172 & 0.7125 & 0.0517 & 0.4134 & 0.0549 \\
			6 & Truth     & 10.6854 & 0.2495 & 0.9077 & 0.0133 & 0.1069 & 0.0164 \\
			  & Surrogate & 10.5825 & 0.2506 & 0.9068 & 0.0134 & 0.1058 & 0.0165 \\ \hline
		\end{tabular}}
	\end{center}
	{\footnotesize {\em Notes}: Moments are computed from 10,000 simulated periods. Both solutions use the same innovations and start from $\bar{K}$ of the ground truth, $\hat{a}=0$, and $\hat{d}=0$, without a burn-in. Parameter values are listed in Table~\ref{apptab:DEQN.accuracy}.}\setlength{\baselineskip}{4mm}
\end{table}

\noindent {\bf Results.} At the interior points, consumption differs on average by at most 0.19\%, $\bar{K}$ by at most 0.33\% (Table~\ref{apptab:DEQN.accuracy}), and the simulated moments by less than 0.5\% (Table~\ref{apptab:DEQN.moments}). At the boundary points these numbers are 0.46\%, 1.15\%, and 1.9\%. The average Euler equation error is below 0.03\% at all points. The six points share $\rho_d=0.8$. To cover other values of $\rho_d$, we also compute the average Euler equation error of the surrogate at the 32 vertices, where $\rho_d$ is 0.2 or 0.9, and at 24 random interior points. It is at most 0.008\% at the vertices, which are part of the training sample, and below 0.005\% at the interior points. In simulations of one million periods per point, the irreversibility constraint binds ($\tilde{C} > {\cal Y}$) only at Point 4, in 3.2\% of the periods under the ground truth and in 3.0\% under the surrogate.

The differences in Table~\ref{apptab:DEQN.moments} are also small relative to the fluctuations of the variables. The means of consumption and investment differ by at most 0.06 standard deviations of the respective series at the interior points and by at most 0.09 standard deviations at the boundary points. The differences are larger for capital: 0.11 standard deviations at Point 2, 0.32 at Point 5, and 0.41 at Point 6. However, capital is not among the observables in Section~\ref{sec:numerics}. Its level affects the estimation only through output and consumption. The means in Table~\ref{apptab:DEQN.moments} and ${\cal Y}=C+I$ imply that mean output under the surrogate is 0.2\% lower at Point 6 and 0.8\% lower at Point 5, which is the largest difference.

\end{appendix}

\end{document}